\documentclass[12pt]{article}

\usepackage[a4paper,margin=1in]{geometry}
\usepackage{setspace}
\usepackage{amsmath,amssymb,amsfonts}
\usepackage{graphicx}
\usepackage{booktabs}
\usepackage{threeparttable}
\usepackage{natbib}
\usepackage{caption}
\usepackage{subcaption}
\usepackage{float}
\usepackage{array}
\usepackage{rotating}
\usepackage{adjustbox}
\usepackage{multirow}
\usepackage{appendix}
\usepackage{bbm}
\usepackage{hyperref}
\hypersetup{
    colorlinks=true,
    citecolor=blue,
    linkcolor=blue,
    filecolor=magenta,      
    urlcolor=blue,
    breaklinks=true,
    pdftitle={AI, disagreement},
}
\usepackage{titlesec}
\usepackage{longtable}
\newcolumntype{L}[1]{>{\raggedright\arraybackslash}p{#1}}
\titleformat{\section}
  {\normalfont\bfseries\fontsize{14}{16}\selectfont}
  {\thesection}{1em}{}

\titleformat{\subsection}
  {\normalfont\bfseries\fontsize{12.5}{15}\selectfont}
  {\thesubsection}{1em}{}

\titleformat{\subsubsection}
  {\normalfont\bfseries\fontsize{12}{14}\selectfont}
  {\thesubsubsection}{1em}{}

\usepackage{tabularx}
\usepackage{threeparttablex, array}

\newcolumntype{Y}{>{\centering\arraybackslash}p{1.8cm}}

\begin{document}


\singlespacing
\title{\Large\bf Does Artificial Intelligence Reduce Investor
Disagreement? Evidence from Human-AI Interactions Data\footnote{We thank Dashan Huang (discussant), Weikai Li (discussant), Danqing Mei (discussant), Pengfei Sui, Da Xu, and conference and seminar participants at CICF, UM-THU AI Workshop, 2026 Dishui Lake International Financial Academic Conference  for helpful comments. We acknowledge research support from the National Natural Science Foundation of China. Please address correspondence to huangsy@hku.hk, shaozh24@mails.tsinghua.edu.cn, songyl@sem.tsinghua.edu.cn, wangty6@sem.tsinghua.edu.cn, xuejian@sem.tsinghua.edu.cn.}}

\author{
\\[.0in]\normalsize Shiyang Huang\\
\normalsize Faculty of Business and Economics, University of Hong Kong\\
\\[.0in]\normalsize Zhenghan Shao\\
\normalsize School of Economics and Management, Tsinghua University\\
\\[.0in]\normalsize Yalin Song\\
\normalsize School of Economics and Management, Tsinghua University\\
\\[.0in]\normalsize Tianyu Wang\\
\normalsize School of Economics and Management, Tsinghua University \\
\\[.0in]\normalsize Jian Xue\\
\normalsize School of Economics and Management, Tsinghua University \\
\\[.0in]}

\date{\normalsize First Draft: January 2026\\ This Draft: August 2026\\}

\maketitle
\thispagestyle{empty}

\newpage
\thispagestyle{empty}
\vspace*{.5in}
\title{\center \Large\bf Does Artificial Intelligence Reduce Investor
Disagreement? Evidence from Human-AI Interactions Data\\}
\vspace{1.2in}
\begin{abstract}
\vspace{0.2in}
\noindent 
We use proprietary microdata on human user--generative AI (GAI) interactions to study how AI-assisted information processing affects investor disagreement. Disagreement rises over the course of a conversation, driven by increasing dispersion across topics despite declining dispersion within topics. This disagreement is economically meaningful: dispersion in beliefs formed after GAI interaction predicts higher subsequent abnormal trading volume, whereas initial-round dispersion does not. GAI responses also contain value-relevant information. The tone of GAI answers shapes users' subsequent expressed beliefs and predicts future stock returns, while the tone of user prompts does not; within-topic response noise declines as conversations progress. Yet users persistently pursue previously activated topics, and later-round GAI responses are not systematically more informative about future returns. These findings suggest that GAI improves the information content of investor beliefs without generating convergence: heterogeneous and persistent information search creates disagreement across topics. Consistent with this mechanism, broader U.S. evidence around ChatGPT's deployment shows greater disagreement following earnings announcements even as information asymmetry declines.

~
\end{abstract}

\newpage
\doublespacing
\setlength{\parskip}{0.2cm}
\setcounter{page}{1}

\section{Introduction}

Financial investors’ use of AI (e.g., large language models, prediction algorithms, robo-analysts) can expand their information sets and systematically shift beliefs about firm value. Investors increasingly rely on these tools in their daily investment activities. Survey evidence from a global sample of 11,000 retail investors highlights the rapid diffusion of generative AI (GAI) in financial decision-making: approximately 50\% of respondents report an intention to use tools such as ChatGPT or Gemini for portfolio selection, while 13\% have already incorporated these technologies into their active investment workflows.\footnote{See: \href{https://www.reuters.com/business/finance/chatgpt-what-stocks-should-i-buy-ai-fuels-boom-robo-advisory-market-2025-09-25/}{Reuters, ``ChatGPT, what stocks should I buy? AI fuels boom in robo-advisory market."}}

Existing studies provide growing evidence that AI affects financial-information production, trading, and market efficiency. \cite{bertomeu2025ban} find that AI tools support analysts’ information production, and that restrictions on these tools reduce market liquidity and forecast accuracy. \cite{cheng2025outages}, \cite{chang2023ai}, and \cite{even2025effect} find that AI tools help retail investors narrow the sophistication gap by improving information processing and supporting information-driven trading. \cite{sheng2024generative} document that institutional adoption of AI helps alpha generation. 
Yet the available evidence generally does not reveal the information paths through which investors interact with AI. Researchers typically observe whether investors use
AI or how market outcomes change after AI becomes available, but not what an investor asks, what the AI returns, or how the investor's expressed belief evolves within the interaction. These unobserved choices are central to disagreement because investors can follow the same firm while examining different economic dimensions of that firm.

To fill this gap, we utilize a proprietary granular dataset of user--platform interactions from one of China’s largest GAI service providers. This dataset includes detailed records of user prompts and corresponding GAI answers, and we can identify stock-related queries at the investor level. Compared with recent studies on the effects of ChatGPT on financial markets relying on exogenous shocks (e.g., ChatGPT outages or regulatory bans), our dataset has advantages in granularity and completeness. These features make the data particularly well suited for our research questions, as they allow us to precisely track investors' information acquisition and belief updating throughout the human--GAI interaction process. More importantly, we can observe multiple rounds of human--GAI interaction for each user. By tracking changes in the same user's beliefs across multiple GAI interactions, we can examine individual belief formation and dispersion across users, identify users' interests in different topics, and distinguish various drivers of belief dispersion, including heterogeneous information and AI sophistication.

AI tools could have ambiguous effects on investors' beliefs and belief dispersion. On the one hand, AI processes earnings calls, filings, news, and alternative data at scale, providing investors with more accurate information about firm fundamentals. As a result, investors may form more homogeneous beliefs. On the other hand, heterogeneous access to AI tools, differences in prompts, data inputs, or interpretation skills can increase disagreement. For instance, investors may be interested in different topics, and they can dig deeper into their interests with the help of AI tools, amplifying the dispersion among investors.  
As another example, the false information embedded in AI-generated answers (``AI hallucination") could introduce noise into investors' belief formation, contributing to the dispersion. \citet{wang2025f} shows that LLMs frequently hallucinate accounting facts—both by deviating from existing financials and by fabricating nonexistent items, implying that AI can shift costs from information processing to information verification. Consequently, it remains an open question whether AI tools enhance informational efficiency and whether they amplify or attenuate dispersion in investors’ beliefs about firms.\footnote{Recent surveys characterize LLM hallucinations as a systematic factuality deficit, where models generate fluent yet unsupported or inconsistent statements \citep{zhang2025siren, huang2025survey}. This ``distorted information" extends beyond blatant fabrication to subtle shifts that undermine the perceived reliability of a claim \citep{sun2024ai}.} 

To conduct our study, we first apply natural language processing techniques to construct a measure of users’ tone toward firms by extracting sentiment from user-generated prompts. Specifically, we quantify sentiment using the finance-domain sentiment model FinBERT and construct a continuous tone index from the predicted sentiment shares \citep{huang2023finbert}. This finance-domain language model incorporates financial knowledge and is better suited for capturing contextual information in financial texts. Based on this tone measure, we calculate tone dispersion across users. We also classify prompts into economic topics, which allows us to distinguish disagreement arising within the same topic from disagreement arising across different topics.

Our analysis yields several key findings. 
First, we document a pronounced increase in the dispersion of user tone as conversations progress from the initial round to Round~2 or the final round of human--GAI interactions. In firm--date--round tests, tone dispersion in Round~2 user prompts increases by 16.3\% relative to the initial round and by 16.5\% after controls and fixed effects. The final-round increase is about 21\%. At the individual conversation level, users' absolute tone also rises in later rounds, indicating that expressed beliefs become more polarized over the course of the interaction. These results provide empirical evidence consistent with recent experimental and theoretical work \citep{glickman2025feedback, acemoglu2025ai}, showing that tone dispersion among users increases with repeated human--GAI interaction.

We then decompose total dispersion into within-topic and between-topic components. The increase in disagreement is concentrated in between-topic dispersion. In the Round~2 comparison, within-topic dispersion declines by approximately 0.28--0.30, whereas between-topic dispersion increases by approximately 2.18--2.19; the final-round comparison shows the same contrast. Thus, users examining the same aspect of a firm become more aligned, while users examining different aspects become increasingly dispersed.

Second, we validate that the disagreement emerging during GAI interaction is economically meaningful. Following the disagreement-based trading framework in \citet{cookson2020don}, we examine whether user-tone dispersion predicts future abnormal trading volume. Dispersion in Round~1 does not predict subsequent abnormal trading volume, whereas dispersion measured in Round~2 and the final round is positively associated with abnormal trading volume across multiple horizons. The market relevance of disagreement therefore emerges as the human--GAI interaction unfolds.

We further examine how GAI shapes human beliefs. GAI may affect belief dispersion through two channels: by transmitting informative signals or by introducing noise into investors’ beliefs. Although the noise channel cannot be completely ruled out, our return-prediction evidence is more consistent with an information-based mechanism. Specifically, we find that the average tone measure derived from GAI answers significantly predicts future stock returns, whereas tone measures derived from user prompts do not. This contrast suggests that GAI answers convey incremental information beyond users’ prior beliefs, rather than merely amplifying existing sentiment. These results are generally consistent with findings in prior studies that AI tools help investors process information and contribute to price discovery \citep{cheng2025outages, chang2023ai, bertomeu2025ban}.

So far, we have established two important facts: (1) users' tone dispersion increases after interacting with GAI, and this increase is driven mainly by between-topic dispersion; and (2) GAI answers contain useful information. At first glance, the increase in dispersion and the informativeness of GAI answers appear contradictory, as information-based theories typically predict that more informative signals can help reduce dispersion. Thus, it is still unclear what drives belief dispersion, particularly the between-topic component. Motivated by behavioral attention theories \citep[see the survey by][]{Gabaix2018}, we exploit the granularity of our data and examine users' topic-search behavior throughout the human--GAI interaction process. We find striking persistence in users’ topic choices across conversation rounds. Among the fifteen distinct topics, a topic raised by a given investor in an earlier round is almost ten times as likely to be queried again in the next round than alternative topics. One potential explanation for this persistence is that continuing within the same topic yields additional information gains. However, the evidence does not support a monotonic incremental-information interpretation: the return predictability of final-round GAI answers is not systematically stronger than that of first-round answers. Consequently, progressively greater return-relevant information acquisition does not fully explain persistence in user prompts; persistent attention to previously activated topics appears to shape investors' information search. This pattern is consistent with \citet{nimark2019inattention}, who show that economic agents may select confirmatory information sources and reduce learning about alternative topics as confidence rises, leading to persistent belief polarization even among fully rational investors.

Finally, we examine the market implications of GAI-shaped disagreement. Dispersion in initial prompts does not predict subsequent abnormal turnover, whereas dispersion emerging after GAI interaction does, suggesting that GAI-shaped disagreement translates into trading activity. Consistent with this evidence, following ChatGPT’s deployment, U.S. earnings announcements generate greater analyst forecast dispersion and difference of opinion, together with higher turnover and idiosyncratic volatility, even as information asymmetry declines. These findings show that improved information processing and greater investor disagreement can coexist: GAI reduces information frictions while amplifying heterogeneous interpretations of common information. This evidence is also consistent with findings in \cite{cheng2025outages}, who document that ChatGPT outages are associated with reduced trading activity and that GAI-assisted trading improves informational efficiency.
Overall, the evidence from the introduction of ChatGPT is broadly consistent with our earlier findings using granular user--GAI interaction data.

In summary, our analysis shows that the use of GAI tools is associated with greater dispersion in investors’ beliefs. GAI answers contain value-relevant information, while investors exhibit strong persistence in topic search and are unlikely to switch to alternative topics. As a result, differences in the information dimensions emphasized across investors can lead to higher overall dispersion. Put differently, investors focus on distinct dimensions of firm-related information, generating greater differences of opinion even as users discussing the same topic become more aligned. This pattern reconciles rising belief dispersion, which is associated with higher trading volume, with the informational content of GAI answers documented in our return-prediction tests.

\section{Related Literature}

Our paper is related to two strands of literature. The first studies investor attention and disagreement. The second examines how artificial intelligence reshapes financial information processing and market behavior.

\subsection{Investor Attention and Disagreement}

A large literature shows that investors face limited attention and costly information processing. As a result, they do not process all public information equally, but selectively allocate attention to information that they perceive as more valuable or easier to interpret \citep{peng2006investor, huang2007rational, sims2003implications, blankespoor2020disclosure}. Empirical studies further show that attention allocation is heterogeneous and persistent across investors, including differences in media-based trading, financial attention, search activity, account logins, and institutional news consumption \citep{da2011search, fang2014media, sicherman2016financial, benrephael2017depends, gargano2018pay, kwan2026institutional}. These findings suggest that investors differ not only in how much attention they pay, but also in where they direct their attention.

This heterogeneity in attention is closely related to investor disagreement. Classic models show that investors may disagree because they have different priors, different information sets, or different interpretations of the same public signal \citep{harris1993differences, kandel1995differential, bamber1997trading}. Public information may reduce disagreement about fundamentals but increase disagreement about prices when investors use public signals to infer others' beliefs \citep{kondor2012more}. Recent evidence also highlights the role of heterogeneous information sets, interpretation, social networks, and echo chambers in shaping disagreement and trading behavior \citep{antweiler2004all, cookson2020don, cookson2023echo}.

Our study contributes to this literature by examining attention and disagreement at the topic level within firm-specific information acquisition. Existing studies mainly observe whether investors pay attention, which stocks they follow, or which information channels they use. In contrast, our dialogue data allow us to observe the specific economic dimensions about which investors seek information within the same firm, such as trading, profitability, governance, disclosure risk, or macroeconomic exposure. This distinction matters because investors may attend to the same firm while focusing on different underlying dimensions. Our setting therefore allows us to examine whether heterogeneity in topic-level attention contributes to the formation and persistence of investor disagreement.

\subsection{Artificial Intelligence and Financial Information Processing}

A growing literature studies how AI and large language models change the production, processing, and use of financial information. Recent studies show that LLMs can extract useful signals from complex disclosures, earnings calls, analyst reports, employee reviews, climate disclosures, and policy communications \citep{shaffer2024scaling, hansen2024simulating, lv2024value, lu2025climate, li2026dissecting}. By lowering the cost of processing complex text, AI may reduce information frictions and improve information diffusion. Consistent with this view, \citet{chang2023ai} find that retail trading becomes more aligned with AI-extracted earnings-call sentiment after the diffusion of ChatGPT. Related studies show that AI adoption affects analysts' research production, trading activity, and market information efficiency \citep{christ2025word, cheng2025outages, bertomeu2025ban}.

At the same time, AI may preserve or amplify disagreement. Because generative AI responds to user-specific prompts, the information users receive depends on what they choose to ask. Personalized interaction can reinforce existing attention patterns and fragment information diets \citep{acemoglu2025ai}. In addition, AI outputs may contain factual errors or noisy signals, especially in domains that require precise numerical and institutional information \citep{sun2024ai, zhang2025siren, huang2025survey, wang2025f}. These considerations imply competing theoretical predictions. On the one hand, AI may reduce disagreement by lowering information-processing costs and providing more precise or accessible information. On the other hand, if investors direct AI toward different topics, interpret responses differently, or receive noisy and personalized information, AI may sustain or even increase belief dispersion.

Our paper speaks directly to this tension. We study how GAI interacts with heterogeneous information demand and whether GAI-assisted information processing leads investors toward greater consensus or greater dispersion. Using granular human--GAI dialogue data, we observe both the topics investors choose to investigate and the information provided in response. This setting allows us to distinguish disagreement arising among investors focused on the same topic from disagreement arising across investors focused on different dimensions of the same firm, and to examine how these forms of disagreement evolve through GAI-mediated information acquisition.

Our study is particularly related to \citet{cookson2020don}, who decompose investor disagreement into within- and across-investment-approach components using a social investing platform. We extend this framework to an AI-mediated information environment. Our topic classifications allow us to distinguish disagreement among users asking about the same topic from disagreement across users focusing on different dimensions of the same firm. The conversational structure further allows us to examine how topic choice, AI-generated information, and subsequent belief formation interact over the course of the information-acquisition process. In doing so, our study connects endogenous attention allocation, AI-assisted information processing, and the formation and market consequences of investor disagreement.

\section{Data and Measurement}

\subsection{The Generative AI Platform Data}

Our primary dataset consists of anonymized human--GAI conversation logs from September through December 2024. Each observation corresponds to a conversation round, defined as one user prompt and the corresponding GAI answer within an ongoing conversation. The raw logs contain prompt and answer texts, conversation identifiers that allow us to reconstruct multi-round interactions, and system metadata such as model and tool types and generation-status flags. To connect conversational behavior to capital-market settings, we match conversations to publicly listed firms using the firm identifier available in the platform logs.

We apply a series of filters to isolate conversations involving firm-specific information acquisition in capital-market settings. We first exclude interactions with generation errors (e.g., \texttt{status = "error"}) and multi-model interactions involving images, which preclude reliable text-based sentiment measurement. We also remove text-processing tasks, including summarization, translation, and polishing, because these interactions primarily involve language editing rather than information acquisition and may mechanically affect measured sentiment. Finally, we exclude conversations unrelated to capital markets, even when a firm name is mentioned, such as product usage, customer support, recruitment, office locations, and other general corporate inquiries. We use the topic-classification procedure described below to identify and remove queries without clearly distinguishable investment-related content.

\begin{figure}[!htbp]
\centering
\caption{Conversation Sample Distributions}
\label{fig:sample_distributions}

\begin{minipage}{0.84\textwidth}
\centering
Panel A. Distribution of Total Rounds\\
\includegraphics[width=\linewidth]{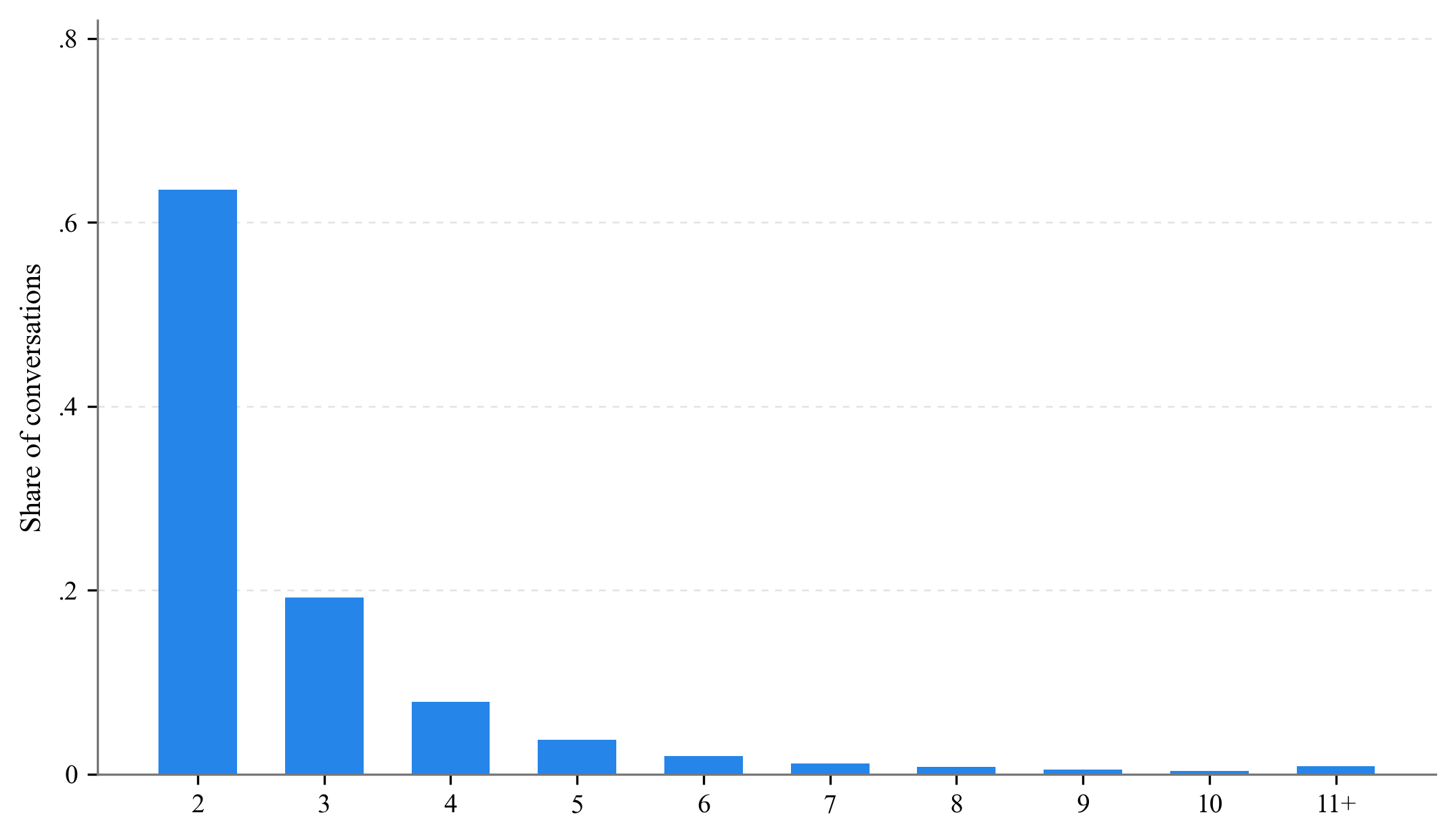}
\label{fig:multi-round}
\end{minipage}

\vspace{0.4em}

\begin{minipage}{0.84\textwidth}
\centering
Panel B. Distribution of Unique Users per Firm\\
\includegraphics[width=\linewidth]{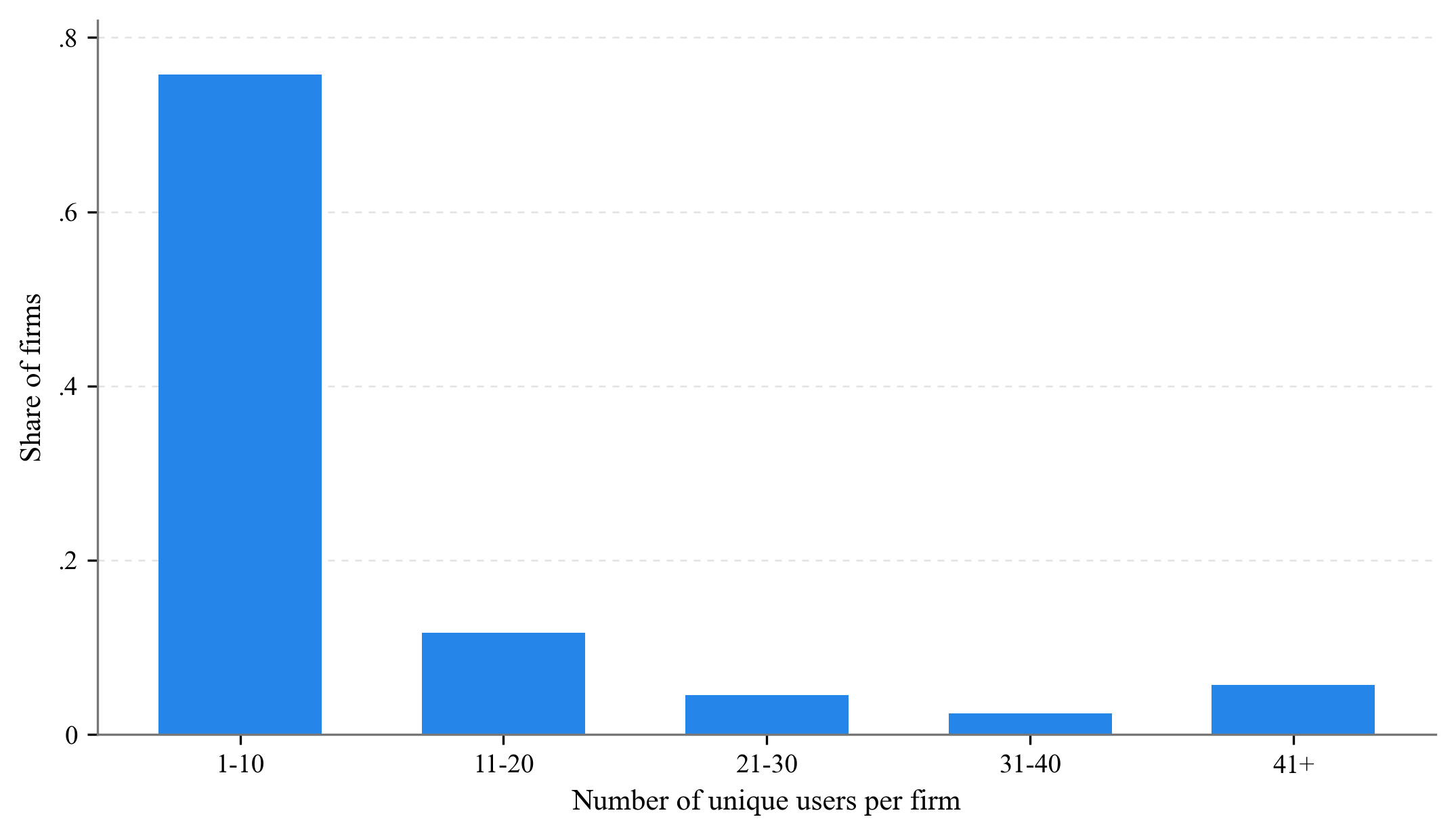}
\label{fig:dis_user}
\end{minipage}

\vspace{0.2em}

\begin{minipage}{0.95\textwidth}
\footnotesize
\textit{Notes:} Panel A plots the distribution of total rounds in multi-turn conversations; the ``11+'' bin aggregates conversations with 11 or more rounds. Panel B plots the distribution of unique users per firm; the ``41+'' bin pools firms with 41 or more unique users.
\end{minipage}
\end{figure}

The resulting data retain the multi-round structure of human--GAI interactions and therefore allow us to examine how users' information acquisition and expressed beliefs evolve over the course of a conversation. Figure~\ref{fig:sample_distributions}, Panel A, reports the distribution of conversation depth. Two-round conversations account for 63.6\% of the sample, followed by three-round conversations at 19.2\%, with the frequency declining substantially for longer conversations. Figure~\ref{fig:sample_distributions}, Panel B, reports the distribution of unique users per firm. Most firms (75.7\%) are associated with 1--10 unique users, while 11.7\% involve 11--20 users, 4.5\% involve 21--30 users, and 2.4\% involve 31--40 users. A small group of firms attracts substantially broader user attention, with 5.7\% of firms discussed by 41 or more unique users.

\subsection{Measuring Topics and Investor Beliefs}

\subsubsection{Topics}

We classify each user query into economically meaningful topic categories using Latent Dirichlet Allocation (LDA). We first estimate an LDA model on the cleaned query text and examine the representative keywords and example queries associated with each latent topic. Based on these keywords and examples, we then manually consolidate closely related latent topics into broader categories relevant to corporate and capital-market information acquisition.

\begin{figure}[!htbp]
\centering
\caption{Topic Composition of User Queries}
\label{fig:topic_composition}
\includegraphics[width=1.05\textwidth]{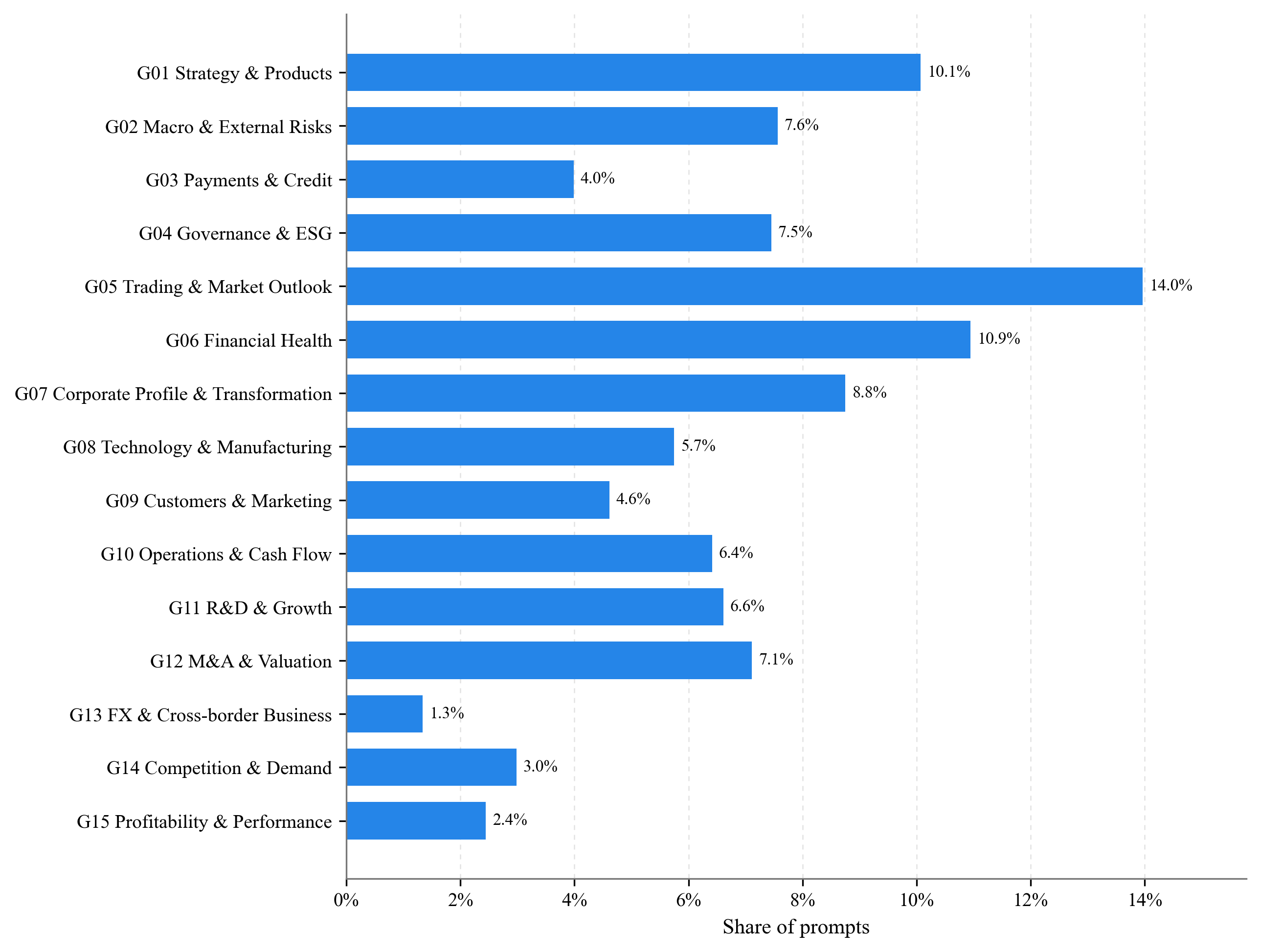}
\begin{minipage}{1.0\textwidth}
\footnotesize
\textit{Notes:} This figure presents the distribution of conversation topics in the final sample. Topic categories are constructed to capture distinct dimensions of financial discussions, such as trading signals, firm fundamentals, and macroeconomic conditions. Representative examples for each topic category are provided in Appendix~\ref{app:topic_classification} to illustrate the conceptual distinctions across classifications.

\end{minipage}
\end{figure}

Figure~\ref{fig:topic_composition} reports the distribution of user queries across the resulting topic groups. The largest categories are Trading and Market Outlook (14.0\%), Financial Health (10.9\%), Strategy and Products (10.1\%), and Corporate Profile and Transformation (8.8\%). Other economically important categories include Macro and External Risks (7.6\%), Governance and ESG (7.5\%), M\&A and Valuation (7.1\%), R\&D and Growth (6.6\%), Operations and Cash Flow (6.4\%), and Technology and Manufacturing (5.7\%). These ten categories account for 84.7\% of user queries. The remaining 15.3\% is distributed across Payments \& Credit, Customers \& Marketing, Foreign Exchange (FX) \& Cross-border Business, Competition \& Demand, and Profitability \& Performance. The distribution indicates that users employ conversational AI to process a broad range of firm-specific, market, and macroeconomic information. We use these topic classifications in the subsequent analyses of topic persistence and belief dispersion.

\subsubsection{Tone}

Following the view that expressed sentiment provides an observable proxy for investors' beliefs (e.g., \citet{baker2007investor, cookson2020don}), we use the tone embedded in user queries to capture investors' assessments of firms. We quantify tone using a finance-domain sentiment model \citep{huang2023finbert}. For each text, we construct the following continuous tone measure:

\begin{equation}
\label{eq:tone_def}
\text{Tone}
=
s_{\text{pos}}
-
s_{\text{neg}},
\end{equation}

where $s_{\text{pos}}$ and $s_{\text{neg}}$ denote the model-implied positive and negative sentiment shares, respectively. Higher values therefore indicate more positive assessments. We construct this measure consistently for both user prompts and GAI answers at the conversation--round level.

We also construct a set of text-feature variables to characterize the amount and linguistic accessibility of information exchanged during each interaction. For each prompt and answer, $\mathit{Length}$ is measured as the total number of words in the corresponding text. We define $\mathit{Readability}$ as the proportion of words that appear in a high-frequency dictionary, with higher values indicating simpler and more readable language. Accordingly, we obtain $\mathit{Length}^{Human}$ and $\mathit{Length}^{GAI}$, as well as $\mathit{Readability}^{Human}$ and $\mathit{Readability}^{GAI}$, for each conversation round.

\subsubsection{Disagreement}

Our main disagreement measure captures dispersion in the tone of user queries across investors discussing the same firm under the same information environment. To construct the disagreement sample, we impose several additional restrictions on the platform sample described above. Table~\ref{tab:sample_selection} summarizes the sample-selection procedure.

We first exclude queries submitted on non-trading days. Queries are assigned to trading dates based on market closing times: a query submitted after the close on trading day $t-1$ and no later than the close on trading day $t$ is assigned to date $t$. This convention ensures that, in the subsequent return-prediction analysis, the information contained in a query does not postdate the corresponding return measurement period. When the same user initiates multiple conversations about the same firm on the same date, we retain only the first conversation. We then restrict the sample to conversations with at least two valid rounds and to Shanghai and Shenzhen A-shares with normal trading status and complete regression variables. Finally, because disagreement is inherently a cross-investor concept, we require each firm--date to contain queries from at least two distinct users.

The resulting unit for measuring disagreement is therefore the firm--date--round. For each firm $i$, date $t$, and conversation round $r$, we measure the dispersion of user tone across investors. To distinguish disagreement among investors focusing on the same information topic from disagreement associated with different information focuses, we apply the law of total variance. Specifically,

\begin{equation}
\label{eq:dispersion_composition}
\mathrm{TotalVar}_{i,t,r}
=
\underbrace{
\sum_{k \in \mathcal{K}_{r}}
\omega_{k r}
\,\mathrm{Var}(\text{Tone} \mid k,r)
}_{\mathrm{WithinVar}_{i,t,r}}
+
\underbrace{
\sum_{k \in \mathcal{K}_{r}}
\omega_{k r}
\left(
\mu_{k r} - \mu_{r}
\right)^2
}_{\mathrm{BetweenVar}_{i,t,r}},
\end{equation}

where $\omega_{kr} = n_{kr} / N_r$ is the share of observations belonging to topic $k$ in round $r$, $\mu_{kr}$ denotes the topic-level mean tone, and $\mu_r$ is the round-level mean tone.

The within-topic component, $\mathrm{WithinVar}_{i,t,r}$, captures disagreement among investors discussing the same information topic. The between-topic component, $\mathrm{BetweenVar}_{i,t,r}$, captures differences associated with investors focusing on different topics whose average tones differ. The decomposition therefore allows us to distinguish disagreement over the interpretation of a common information dimension from disagreement arising from heterogeneous information attention.

For empirical implementation, we express each dispersion measure in standard-deviation units. Specifically, $\mathrm{\textit{Dispersion}}_{i,t,r}$ is defined as the square root of total tone variance, while $\mathrm{\textit{Dispersion}}^{Within}_{i,t,r}$ and $\mathrm{\textit{Dispersion}}^{Between}_{i,t,r}$ are defined as the square roots of the corresponding variance components. We multiply these measures by 100 in the regression analyses to facilitate interpretation of the estimated coefficients.

\subsection{U.S. Data}

Our U.S. equity sample consists of common stocks listed on the NYSE, AMEX, and NASDAQ, excluding firms in the financial and utilities sectors. To mitigate the influence of small and illiquid stocks, we further exclude stocks with prices below \$5 per share. Stock-level return and trading data are obtained from the Center for Research in Security Prices (CRSP), while accounting information is drawn from Compustat. The main sample spans December 2020 through November 2024, covering two years before and two years after the release of ChatGPT. For the earnings-announcement analysis, we require complete data availability, with at least two months of observations both before and after each announcement window.

\subsection{Summary Statistics}

Table~\ref{tab:descriptive_statistics} reports summary statistics for the variables used in the empirical analysis. Panel A summarizes total, within-topic, and between-topic dispersion in human-query tone, together with the associated text-feature measures. Panel B reports conversation-level variables used to examine human tone updating and prompt-level human and GAI tone measures used in the return-prediction analysis. Panel C reports standard firm--date controls. Panel D reports benchmark variables from the U.S. equity market used in the external-validation analysis.

Our main investor-disagreement measure, $\mathrm{\textit{Dispersion}}_{i,t,r}$, has a mean of 13.085 at the firm--date--round level, with substantial cross-sectional and time-series variation (SD = 18.580). The mean of $\mathrm{\textit{Dispersion}}^{Between}_{i,t,r}$ is 11.044, compared with 3.117 for $\mathrm{\textit{Dispersion}}^{Within}_{i,t,r}$. This pattern provides preliminary evidence that differences in the information dimensions emphasized by investors constitute an important component of overall belief heterogeneity.

\section{Generative AI Interactions and Investor Disagreement}
\label{sec:base}
This section establishes the paper's main empirical pattern. We first examine whether investor disagreement changes as conversations progress. We then decompose total dispersion into within-topic and between-topic components. The decomposition distinguishes disagreement among investors examining the same economic dimension from disagreement associated with the different dimensions investors emphasize.

\subsection{Disagreement across Conversation Rounds}

Table~\ref{tab:ttest_totaldisp_twoheaders} reports univariate difference-in-means tests examining how user-tone dispersion evolves across conversation rounds. The dependent variable, $Dispersion_{i,t,r}$, is measured at the firm--date--round level. The results show that user-tone dispersion increases as conversations progress. Average dispersion rises from 11.639 in Round~1 to 13.540 in Round~2, implying a statistically significant increase of 1.901 (s.e.\ = 0.297). A similar pattern holds when comparing Round~1 with the final round. Dispersion increases from 11.639 in Round~1 to 14.076 in the final round, corresponding to an increase of 2.437 (s.e.\ = 0.299), which is also statistically significant at the 1\% level. These univariate results suggest that repeated interactions with GAI are associated with higher user-tone dispersion across rounds.

To mitigate potential endogeneity concerns, we next estimate panel regressions at the firm--date--round level. Our baseline specification is given by
\begin{equation}
\label{eq:baseline_dispersion}
Dispersion_{i,t,r}
=
\alpha
+
\beta D_{i,t,r}
+
\gamma X_{i,t,r}
+
\mu_i
+
\lambda_t
+
\varepsilon_{i,t,r},
\end{equation}
where $Dispersion_{i,t,r}$ measures user disagreement for firm $i$ on date $t$ in conversation round $r$, constructed identically to Table~\ref{tab:ttest_totaldisp_twoheaders}. The indicator variable $D_{i,t,r}$ captures the progression of human--GAI interactions across conversation rounds. $D_{i,t,r}$ is defined as either $D^{Round2}_{i,t,r}$, which equals one for Round~2 and zero for Round~1, or $D^{Final}_{i,t,r}$, which equals one for the final round and zero for Round~1. The vector $X_{i,t,r}$ includes controls for prompt characteristics, such as the standard deviations of prompt length ($LengthSD^{Human}_{i,t,r}$) and readability ($ReadabilitySD^{Human}_{i,t,r}$), as well as firm characteristics, including stock return reversal, momentum, firm size, turnover, the book-to-market ratio, and news tone. Firm fixed effects $\mu_i$ absorb time-invariant heterogeneity across firms, while date fixed effects $\lambda_t$ control for common shocks affecting all firms on the same day. If later interactions are associated with greater divergence in user interpretations, we expect positive coefficients on $D^{Round2}_{i,t,r}$ and $D^{Final}_{i,t,r}$, indicating higher user disagreement in later rounds relative to Round~1.

Table~\ref{tab:GAIandUserDisagreement} reports how user disagreement evolves over the course of human--GAI interactions. Panel A presents results at the firm--date--round level, where the dependent variable is $Dispersion_{i,t,r}$. Columns~(1) and (2) compare Round~2 with Round~1 using $D^{Round2}$, while Columns~(3) and (4) compare the final round with Round~1 using $D^{Final}$. The estimates show that disagreement increases significantly as conversations proceed. In Columns~(1) and (2), dispersion in Round~2 is higher than in Round~1 by 1.901 and 1.916, respectively. Relative to the Round~1 mean dispersion of 11.639, these estimates correspond to economically meaningful increases of approximately 16.3\% and 16.5\%. In Columns~(3) and (4), dispersion in the final round is higher than in Round~1 by 2.437 and 2.448, respectively, representing increases of approximately 20.9\% and 21.0\% relative to the Round~1 mean. These effects remain statistically significant after controlling for firm and date fixed effects, dispersion in prompt length and readability, firm characteristics, and news tone.

Panel B examines whether individual users also express more polarized beliefs as the conversation progresses. The dependent variable is $|Tone^{Human}_{c,r}|$, measured at the conversation--round level. This variable captures the extremeness of a user's expressed tone and therefore serves as a proxy for belief polarization. Columns~(1) and (2) compare the second round with the first round, while Columns~(3) and (4) compare the final round with the first round. The second-round indicator is positive and significant, with coefficients of 2.046 and 1.667. Relative to the Round~1 mean absolute tone of 9.799, these estimates imply increases in expressed polarization of approximately 20.9\% and 17.0\%, respectively. The final-round indicator is also positive and significant, with coefficients of 2.397 and 1.906, corresponding to increases of approximately 24.5\% and 19.5\% relative to the Round~1 mean. These results indicate that users express more extreme beliefs in later rounds of the conversation.

Columns~(2) and (4) further include user and topic fixed effects, in addition to firm and date fixed effects. This specification absorbs time-invariant differences across users, such as persistent language style, baseline communication habits, and stable preferences for particular types of information. It also controls for average differences across topics. Therefore, the estimates are less likely to be driven by cross-user heterogeneity or topic composition, and more directly capture within-user changes in expressed polarization as interactions proceed.

Overall, the evidence in Table~\ref{tab:GAIandUserDisagreement} suggests that continued GAI use is associated with greater belief dispersion across users and stronger belief polarization within users. These findings complement experimental and theoretical studies on human--GAI feedback loops and personalized information environments \citep{glickman2025feedback, acemoglu2025ai}, showing that disagreement among users can increase rather than decline during repeated GAI interactions.

\subsection{Within-Topic and Between-Topic Disagreement}

To further distinguish the sources of disagreement, we decompose overall dispersion into within-topic and between-topic components and estimate the following specification:

\begin{equation}
\label{eq:within_between}
Dispersion^{k}_{i,t,r}
=
\alpha^{k}
+
\beta^{k} D_{i,t,r}
+
\gamma^{k} X_{i,t,r}
+
\mu_i
+
\lambda_t
+
\varepsilon^{k}_{i,t,r},
\end{equation}

where $k \in \{\text{Within}, \text{Between}\}$, and $D_{i,t,r}$ is defined as either $D^{Round2}_{i,t,r}$ or $D^{Final}_{i,t,r}$. $Dispersion^{Within}_{i,t,r}$ captures disagreement among users discussing the same topic, whereas $Dispersion^{Between}_{i,t,r}$ reflects disagreement across different topics within the same firm--date--round. This decomposition allows us to assess whether changes in disagreement across conversation rounds arise from increased divergence within topics or from dispersion across topic-level interpretations. In all specifications, standard errors are two-way clustered by firm and date. When overall dispersion is decomposed into within-topic and between-topic components, we expect the association to differ across dimensions. If continued interactions primarily broaden the range of topics or frames through which users engage with firm-related information, the positive association should be concentrated in between-topic dispersion. Accordingly, we expect a positive coefficient on the round indicator when $Dispersion^{Between}_{i,t,r}$ is the dependent variable, while the association with $Dispersion^{Within}_{i,t,r}$ is expected to be weak or statistically insignificant.

Table~\ref{tab:within_and_across} decomposes user disagreement into within-topic and between-topic components to examine how disagreement evolves across conversation rounds. Columns~(1)--(4) compare Round~2 with Round~1, while Columns~(5)--(8) compare the final round with Round~1. Columns~(1)--(2) and (5)--(6) report results for \textit{$Dispersion^{Within}_{i,t,r}$}, capturing disagreement among users discussing the same topic, while Columns~(3)--(4) and (7)--(8) focus on \textit{$Dispersion^{Between}_{i,t,r}$}, reflecting disagreement across different topics within the same firm--date--round.

The results reveal a clear contrast between within-topic and between-topic disagreement. In Columns~(1) and (2), the coefficient on the second-round indicator is negative and statistically significant. The estimated coefficients are $-0.300$ and $-0.279$, respectively. Columns~(5) and (6) show a similar decline in within-topic dispersion in the final round, with estimated coefficients of $-0.282$ and $-0.253$. In contrast, Columns~(3) and (4) show a large and statistically significant increase in between-topic dispersion in the second round, with estimated coefficients of 2.175 and 2.190. Columns~(7) and (8) show that between-topic dispersion also increases significantly in the final round, with estimated coefficients of 2.694 and 2.696. These estimates remain significant after controlling for firm and date fixed effects, prompt-level characteristics, firm characteristics, and news tone.\footnote{Appendix Table~\ref{tab:fixed_round1_topic_weights} confirms that this result is not mechanically driven by changes in topic weights across rounds. When topic weights are fixed at their Round-1 values, within-topic dispersion continues to decline and between-topic dispersion continues to increase.}

These findings indicate that the increase in overall disagreement is driven primarily by divergence across topics rather than greater disagreement within a given topic. GAI interactions are associated with greater alignment conditional on a common information dimension, while disagreement increases across investors who focus on different dimensions of the same firm. This coexistence of within-topic convergence and between-topic divergence constitutes the central tension in our findings and motivates our subsequent analysis of the information and attention channels underlying these opposing forces \citep{banerjee2018transparency}.

\section{Market Consequences of GAI-Shaped Disagreement}
The preceding analyses establish that disagreement increases as human--GAI interactions progress and that this increase is concentrated in between-topic dispersion. We next ask whether the disagreement formed during these interactions is economically consequential.

Table~\ref{tab:dispersion_abnormal_log_volume} examines whether user-tone dispersion predicts subsequent abnormal log trading volume. Following \citet{cookson2020don}, we use the same market-trading outcome measure to validate whether the disagreement observed in user prompts is economically meaningful. We separately use dispersion measured in the first, second, and final rounds of the conversation and relate each measure to abnormal log trading volume over one-, two-, three-, and five-day horizons.

For each conversation round $r$ and return horizon $h$, we estimate the following firm--date-level panel regression:
\begin{equation}
\label{eq:dispersion_trading}
\begin{aligned}
AbLogVolume_{i,[t,t+h]}
={}&
\alpha_{h,r}
+\beta_{h,r} Dispersion^{Human}_{i,t,r}
+\Gamma_{h,r}' X_{i,t} \\
&+\mu_i+\lambda_t+\varepsilon_{i,t,h,r}.
\end{aligned}
\end{equation}
We estimate Equation~\eqref{eq:dispersion_trading} separately for $h\in\{1,2,3,5\}$ and $r\in\{1,2,-1\}$. Here, $AbLogVolume_{i,[t,t+h]}$ denotes abnormal log trading volume over the future window $[t,t+h]$, measured relative to the stock's historical benchmark over $[t-60,t-1]$. $Dispersion^{Human}_{i,t,r}$ denotes user-tone dispersion measured in Round~1, Round~2, or the final round, with $r=-1$ denoting the final round. $X_{i,t}$ includes $Reversal$, $Momentum$, $LnSize$, $Turnover$, $BM$, and $News$, while $\mu_i$ and $\lambda_t$ denote firm and date fixed effects, respectively. The coefficient $\beta_{h,r}$ captures whether disagreement measured at a given stage of the human--GAI interaction predicts subsequent abnormal log trading volume. Standard errors are two-way clustered by firm and date.
Table~\ref{tab:dispersion_abnormal_log_volume} reveals a sharp distinction across conversation rounds. Panel A shows that dispersion measured in Round~1 does not significantly predict abnormal log trading volume at any horizon. In Panel B, the coefficients on Round~2 dispersion range from 0.065 to 0.079 and are positive and statistically significant across all four horizons. Panel C reports a similar pattern for final-round dispersion: the coefficients range from 0.063 to 0.075 and are also statistically significant across all four horizons. The consistency across post-interaction rounds and trading windows suggests that disagreement emerging during the conversation predicts subsequent trading demand that is not captured by initial-round dispersion.\footnote{Appendix Table~\ref{tab:dispersion_trading_outcomes} confirms this pattern using abnormal turnover as an alternative outcome. Round~1 dispersion remains insignificant, whereas Round~2 and final-round dispersion are positive and statistically significant across all four future windows.}

The timing of this relation is informative. Initial disagreement---measured before the conversation has substantially progressed---has little relation with subsequent abnormal log trading volume. Disagreement observed after GAI interaction, however, is systematically associated with greater trading activity. Thus, the additional dispersion that emerges through the interaction appears to reflect economically meaningful differences in investors' beliefs rather than purely linguistic variation in user prompts.

These findings are consistent with classic disagreement-based trading theories in which heterogeneous beliefs generate offsetting trading demands. More importantly for our setting, the results show that the market relevance of disagreement emerges as the human--GAI interaction unfolds.

\section{Why Does GAI Generate Both Convergence and Divergence?}

We organize the mechanism analysis in two stages. We first test whether GAI answers provide value-relevant information that enters users' beliefs or instead introduce noise. We then examine whether persistent and heterogeneous topic choices explain why informative GAI interactions generate convergence within topics but divergence across topics.

\subsection{GAI-Generated Information and Human Belief Updating}

We first establish that GAI answers actively enter users' belief-formation process. Specifically, we examine whether the tone embedded in the Round~1 GAI answer predicts the tone of the user's subsequent query, conditional on the user's initial tone:
\begin{equation}
\label{eq:human_update_gai}
Tone^{Human}_{i,t,c,r=2}
=
\alpha
+
\beta Tone^{GAI}_{i,t,c,r=1}
+
\rho Tone^{Human}_{i,t,c,r=1}
+
\Gamma' Z_{i,t,c,r=1}
+
\mu_i
+
\lambda_t
+
\varepsilon_{i,t,c},
\end{equation}
where $Tone^{Human}_{i,t,c,r=2}$ is the user's tone in Round~2 of the same conversation. The key independent variable, $Tone^{GAI}_{i,t,c,r=1}$, captures the tone embedded in the Round~1 GAI answer. We control for $Tone^{Human}_{i,t,c,r=1}$ so that $\beta$ captures the association between GAI tone and subsequent human tone conditional on the user's initial expressed belief. The vector $Z_{i,t,c,r=1}$ includes prompt and answer characteristics, such as user-prompt length and readability and GAI-answer length and readability, as well as firm characteristics including $Reversal$, $Momentum$, $LnSize$, $Turnover$, and $BM$, and news tone. We incrementally add firm, date, and topic fixed effects across columns. Standard errors are two-way clustered by firm and date and reported in parentheses. The coefficient $\beta$ captures whether users' subsequent expressed beliefs move with the tone conveyed by the GAI answer, after accounting for their initial expressed beliefs.

Table~\ref{tab:GAI_human_updating} shows that $Tone^{GAI}_{r=1}$ is positive and highly significant across all specifications. The coefficient ranges from 0.049 to 0.063 and remains stable after controlling for characteristics of both the user prompt and the GAI answer, standard firm characteristics, firm and date fixed effects, and topic fixed effects. Human tone in Round~1 also strongly predicts human tone in Round~2, consistent with persistence in users' prior beliefs.\footnote{Because this regression does not require the construction of firm--date-level dispersion, Appendix Table~\ref{tab:appendix_dispersion_sample} repeats the analysis using a sample that retains observations from firm--dates with at least two users. The results remain similar.}

The positive association between GAI tone and subsequent human tone indicates that GAI-generated content is not merely passive background information. Rather, the information supplied by GAI systematically influences how users subsequently express their views about the firm.

\subsection{Information Content and Within-Topic Convergence}
A decline in within-topic disagreement does not by itself establish whether GAI answers contain value-relevant information, because a similar pattern could arise if GAI simply generates similar but uninformative language. We therefore directly test whether the tone embedded in GAI answers predicts future stock returns.

AI can lower information-processing costs and help users extract signals more quickly (e.g., \citealp{cheng2025outages}). However, improved fluency and accessibility do not guarantee informativeness and accuracy. Prior work shows that LLMs can produce plausible but incorrect content \citep{huang2025survey}, ranging from misstatements of reported figures to outright invention of nonexistent items \citep{wang2025f}. AI-generated outputs may also induce unwarranted confidence and lead users to overreact to low-value or uninformative cues \citep{messeri2024artificial, croom2025interactivity}. Consistent with this concern, we ask whether the tone embedded in GAI outputs contains return-relevant information and whether this predictive relation differs across conversation rounds.

For each conversation round $r$, we regress future stock returns on GAI-answer tone while controlling for the tone expressed in the corresponding user prompt:
\begin{equation}
\label{eq:tone_ret_new}
Ret_{i,t,t+h}
=
\alpha
+
\beta Tone^{GAI}_{i,t,c,r}
+
\rho Tone^{Human}_{i,t,c,r}
+
\Gamma' X_{i,t}
+
\mu_i
+
\lambda_t
+
\varepsilon_{i,t,c,r},
\end{equation}
where $Ret_{i,t,t+h}$ denotes the cumulative stock return for firm $i$ from date $t$ to $t+h$, with $h \in \{1,2,3,5\}$. In Table~\ref{tab:GAI_stock_return}, we focus on GAI tone measured in Round~1. $X_{i,t}$ includes standard firm characteristics and news tone, while $\mu_i$ and $\lambda_t$ denote firm and date fixed effects, respectively.

Table~\ref{tab:GAI_stock_return} reports the results for Round~1. The coefficient on Round~1 GAI-answer tone is positive and statistically significant for the two- and three-day returns, with estimates of 0.162 and 0.194, respectively. The coefficients are positive but statistically insignificant for the one- and five-day returns. Human tone, included as a control, remains statistically insignificant across all specifications. These results indicate that GAI answers contain return-relevant information beyond the beliefs expressed in users' prompts.

Table~\ref{tab:within_sd_ai} provides further evidence on the quality of the information generated by GAI. We define $ResponseNoise^{GAI}_{i,t,r}$ as the within-topic dispersion of GAI-answer tone. Conditional on users asking about the same information dimension, greater dispersion means that GAI provides more heterogeneous directional assessments and therefore serves as a proxy for noisier, less precise signals. This measure does not directly capture factual errors or hallucinations, because responses within a topic may still differ in their underlying prompts and information inputs.

The estimates show that conditional response noise declines significantly as conversations progress. Relative to Round~1, $ResponseNoise^{GAI}$ decreases by 0.482 in Round~2 and by 0.694 in the final round. Both estimates are statistically significant at the 1\% level and remain robust after controlling for prompt heterogeneity, firm characteristics, firm fixed effects, and date fixed effects. Thus, conditional on a given topic, later-round GAI answers become more internally consistent in their directional signals. Together with the return-predictability results in Table~\ref{tab:GAI_stock_return}, this pattern is consistent with improved signal precision within topics rather than a deterioration in information quality as interactions proceed.

\subsection{Persistent Attention and Between-Topic Divergence}
\label{sec:topic_persistence}

The preceding return-predictability and response-noise results indicate that GAI provides value-relevant information and improves signal consistency within topics. This information channel can explain within-topic convergence, but not the increase in total disagreement. Because the increase is concentrated in between-topic dispersion, we next examine whether users persistently allocate attention to previously activated topics rather than converging toward a common information set.

\begin{figure}[!htbp]
    \centering
    \caption{Topic Persistence within Conversation}
    \label{fig:topic_transition_all}

    \includegraphics[width=1.0\textwidth]{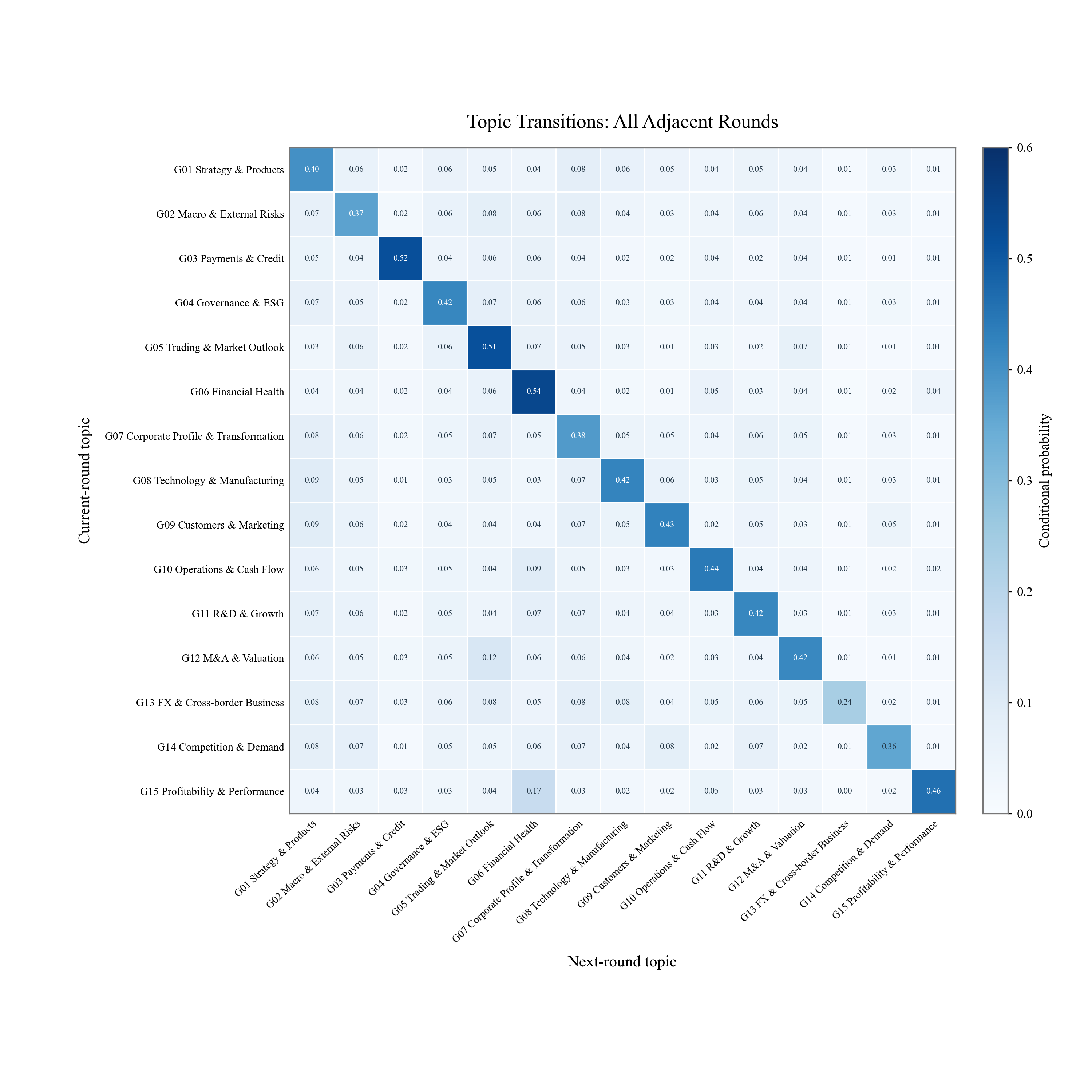}

    \vspace{0.3em}

    \begin{minipage}{0.95\textwidth}
        \footnotesize
        \textit{Notes:} This figure reports topic transition probabilities across all adjacent conversation rounds. Rows indicate the topic appearing in the current round ($r$), and columns indicate the topic appearing in the next round ($r+1$). Each cell reports the conditional probability that topic $y$ appears in round $r+1$, given that topic $x$ appears in round $r$. Darker cells indicate higher transition probabilities. Additional transition matrices from Round~1 to Round~2 and from Round~1 to the final round are reported in Appendix Figures~\ref{app_fig:topic_transition_r1_r2} and~\ref{app_fig:topic_transition_r1_last}.
    \end{minipage}
\end{figure}

\begin{figure}[!htbp]
    \centering
    \caption{Topic Persistence among Users with Multiple Topic Knowledge}
    \label{fig:topic_transition_diverse}

    \includegraphics[width=1.0\textwidth]{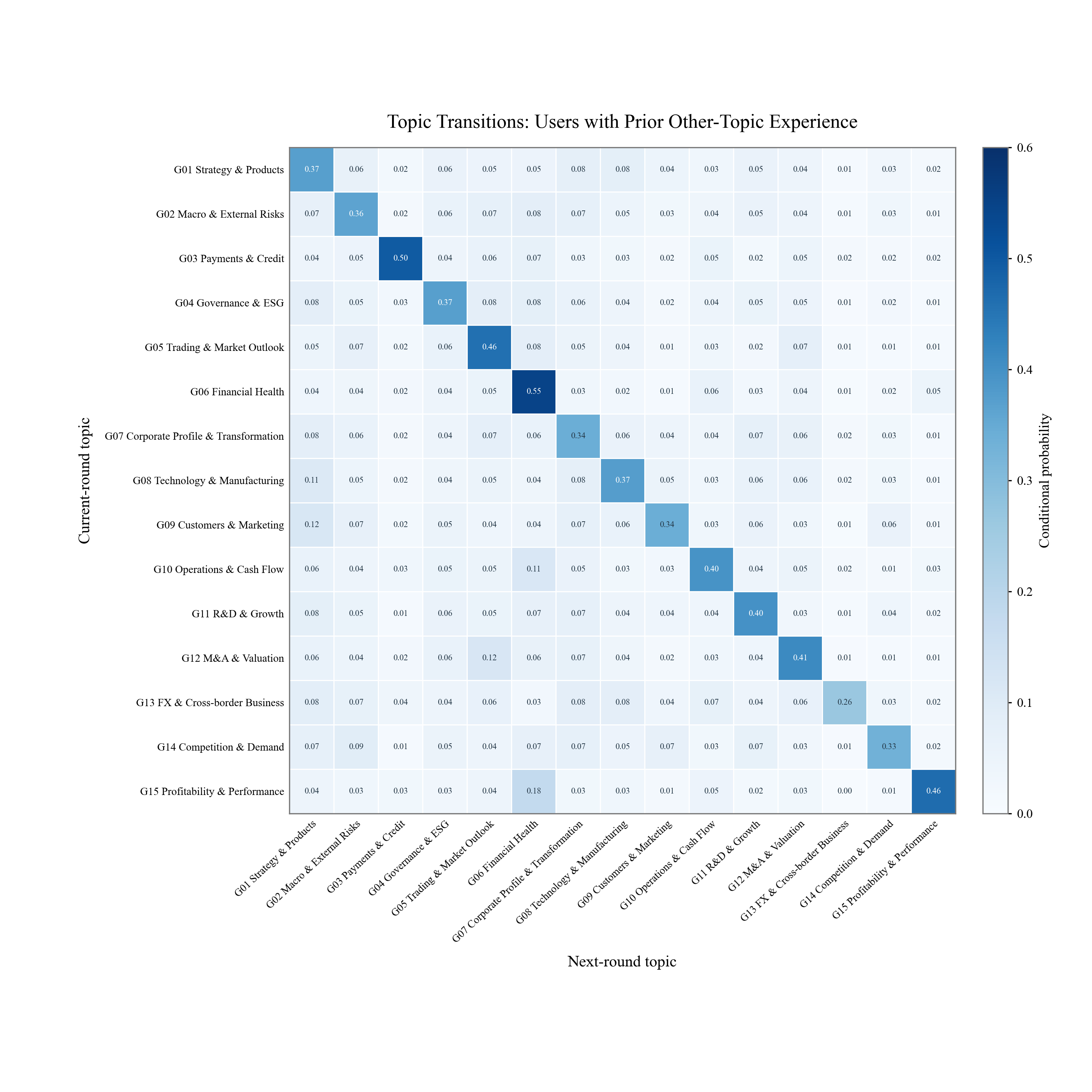}

    \vspace{0.3em}

    \begin{minipage}{0.95\textwidth}
        \footnotesize
        \textit{Notes:} This figure reports transition probabilities across adjacent conversation rounds. The sample is restricted to users with prior other-topic searching history, defined as users who asked about at least one topic different from the current conversation's Round~1 topic in an earlier conversation. Rows indicate the topic appearing in the current round ($r$), and columns indicate the topic appearing in the next round ($r+1$). Each cell reports the conditional probability that topic $y$ appears in round $r+1$, given that topic $x$ appears in round $r$. Darker cells indicate higher transition probabilities.
    \end{minipage}
\end{figure}

Figures~\ref{fig:topic_transition_all} and~\ref{fig:topic_transition_diverse} report topic transition probabilities across adjacent conversation rounds. In each heatmap, rows indicate the topic in round $r$, columns indicate the topic in round $r+1$, and each cell reports the conditional probability that topic $y$ appears in round $r+1$ given that topic $x$ appears in round $r$.

Figure~\ref{fig:topic_transition_all} shows pronounced diagonal dominance. Across most topic categories, users are substantially more likely to continue discussing the same topic than to switch to an alternative one. This pattern indicates strong persistence in information search: once a particular firm dimension becomes salient, users tend to deepen their inquiries along that dimension rather than reallocate attention across topics.\footnote{One concern is that topic persistence may simply reflect limited topic knowledge or information set. Figure~\ref{fig:topic_transition_diverse} addresses this concern by restricting the sample to users with other-topic searching history, defined as users who asked about at least one topic different from the current conversation's Round~1 topic in an earlier conversation. The transition matrix remains strongly diagonal, suggesting that persistence is not driven solely by users being confined to a narrow topic domain.}

Table~\ref{tab:HumanUserTopicPersistence} formally examines this pattern using a topic--transition-level regression design. For the transition from Round~1 to Round~2, we expand each conversation into topic-specific observations, with one observation for each possible topic $k$. We define $Topic_{i,t,r,k}$ as an indicator equal to one if topic $k$ appears in round $r$ and zero otherwise. We then regress the Round~2 topic indicator on the corresponding Round~1 topic indicator:
\begin{equation}
\label{eq:topic_persistence}
Topic_{i,t,r=2,k}
=
\alpha
+
\beta Topic_{i,t,r=1,k}
+
\gamma X_{i,t,r=1}
+
\theta_k
+
\mu_i
+
\lambda_t
+
\varepsilon_{i,t,r=2,k},
\end{equation}
where $X_{i,t,r=1}$ includes the length and readability of the Round~1 prompt, together with firm characteristics including stock return reversal, momentum, firm size, turnover, the book-to-market ratio, and news tone. $\theta_k$, $\mu_i$, and $\lambda_t$ denote topic, firm, and date fixed effects, respectively. We estimate Equation~\eqref{eq:topic_persistence} using Poisson pseudo-maximum likelihood (PPML), with standard errors two-way clustered by firm and date.

Across specifications, the coefficient on $Topic_{i,t,r=1,k}$ is positive and highly significant. In the fully specified model, the coefficient is 2.283, implying that a topic is approximately $e^{2.283}=9.81$ times as likely to appear in Round~2 when it was discussed in Round~1. The estimate is highly stable after adding prompt characteristics, firm controls, and firm and date fixed effects.\footnote{The results still hold if we restrict the sample to users with prior other-topic searching history.} These results confirm that users' information acquisition is strongly path dependent: once a topic is activated, subsequent queries remain disproportionately concentrated on that same information dimension.

This persistence provides a natural explanation for the increase in between-topic disagreement. GAI does not necessarily induce different users to converge toward a common set of information dimensions. Instead, persistent topic choices generate segmented search paths in which users examine different aspects of the same firm. Thus, greater within-topic alignment can coexist with greater disagreement across topics.

We next examine whether characteristics of the GAI answer affect the persistence of these search paths. We construct $TopicPersistence_{i,t,c,r=2}$, an indicator equal to one if the topic in Round~2 is the same as the topic in Round~1 within the same conversation. We estimate:
\begin{equation}
\label{eq:stickiness}
\begin{aligned}
TopicPersistence_{i,t,c,r=2}
=&\ \beta_1 Source^{GAI}_{i,t,c,r=1}
+\beta_2 HardInfo_{i,t,c,r=1}
+\Gamma' Controls_{i,t,c,r=1}  \\
&+\alpha_i+\delta_t+\varepsilon_{i,t,c,r}.
\end{aligned}
\end{equation}
where $Source^{GAI}_{i,t,c,r=1}$ captures source provision in the Round~1 GAI answer. We use two measures: an indicator for whether the answer provides any cited source and the number of cited sources conditional on source provision. $HardInfo_{i,t,c,r=1}$ equals one if the Round~1 topic is hard-information intensive. Controls include Round~1 answer length and readability, firm characteristics, and news tone. Firm and date fixed effects are included where indicated, and standard errors are two-way clustered by firm and date.

Table~\ref{tab:GAI_topic_stickiness} shows that source provision is negatively associated with topic persistence. Columns~(1) and (2) use the full sample of multi-round conversations occurring on trading days and examine whether the Round~1 GAI answer provides any cited source. In Column~(2), the coefficient on $Source^{GAI}$ is $-0.154$, implying that the conditional probability of topic persistence is approximately $e^{-0.154}-1=-14.3\%$ lower when the Round~1 GAI answer provides a cited source. Columns~(3) and (4) restrict the sample to conversations in which the Round~1 GAI answer provides at least one cited source and examine variation in the number of cited sources. Among these sourced conversations, a larger number of cited sources is associated with weaker persistence. In Column~(4), the coefficient on $SourceCount^{GAI}$ is $-0.008$, implying a relative decline of approximately 0.8\% for each additional cited source.

Hard-information-intensive topics are more likely to generate continued inquiry. These patterns suggest that topic persistence is not simply a mechanical feature of conversational interaction. When GAI answers provide more cited sources, users are more likely to move beyond the current topic; when the topic requires more intensive information processing, they are more likely to continue along the existing search path.

Overall, the evidence points to persistent attention as an important source of between-topic divergence. GAI improves users' ability to investigate the dimensions they choose, but heterogeneous and path-dependent topic selection prevents these improvements from translating into convergence toward a common information set.

\subsection{Incremental Information Acquisition or Attention Persistence?}

The strong topic persistence documented in Section~\ref{sec:topic_persistence} naturally raises the question of why users continue querying within the same topic. One possibility is incremental information acquisition: users may persist because successive GAI interactions provide increasingly informative signals. Alternatively, continued querying may reflect behavioral persistence in information search, whereby an initially activated topic continues to guide subsequent attention even without systematic gains in return-relevant information.

We distinguish between these possibilities by examining whether the return predictability of GAI-answer tone changes between the first and final conversation rounds. We estimate an interaction specification that compares GAI-answer tone in Round~1 with tone in the final round, while controlling for human tone, firm characteristics, news tone, and fixed effects. The coefficient-difference test asks whether the return-relevant information embedded in GAI answers differs across the two rounds.

Table~\ref{tab:return_predictability_rounds} reports the results. The interaction coefficients between GAI-answer tone and the final-round indicator are -0.062, -0.062, -0.000, and 0.082 for the one-, two-, three-, and five-day returns, respectively, and none is statistically significant. Thus, we do not find evidence that the predictive power of GAI-answer tone is systematically stronger in the final round than in Round~1. The results suggest that continued interaction is unlikely to be explained by a systematic increase in return-relevant information embedded in later-round GAI answers.

The distinction helps reconcile the two sides of our main result. Users become more aligned conditional on a chosen topic, yet their persistent pursuit of different topics can simultaneously widen disagreement across investors. Topic persistence therefore appears more consistent with behavioral persistence in information search than with a systematic strengthening of return-relevant information across rounds.

\section{ChatGPT and Market-Wide Disagreement}
Our proprietary conversation data allow us to observe belief formation at unusually high frequency, but they cover a specific platform and a relatively short sample period. We therefore examine whether the central pattern observed in the dialogue data also appears in a broader market setting after generative AI becomes widely accessible.

We focus on the release of ChatGPT and examine investor responses around earnings announcements in the U.S. equity market. Earnings announcements provide a useful setting because they deliver salient, firm-specific public information at well-defined points in time. If GAI primarily reduces information-processing frictions, the post-announcement information environment should improve after ChatGPT becomes available. At the same time, if GAI enables market participants to process different dimensions of the same disclosure, disagreement need not decline and may instead increase.

We study a set of variables that capture disagreement and information asymmetry around earnings announcements. Our primary disagreement proxy is analyst forecast dispersion ($AnalystDispersion$), which directly measures cross-analyst heterogeneity in expectations and has been widely used as a benchmark for belief disagreement. Because analyst forecast dispersion may reflect both differences in beliefs and information asymmetry, we also use two machine-based measures from \cite{wang2025}: difference of opinion ($DO$) and information asymmetry ($IA$). Following \cite{wang2025}, we use orthogonalized versions of these measures, with DO and IA residualized with respect to each other to isolate their distinct components. We also examine market-based measures that reflect disagreement-driven trading and heterogeneous belief updating. Higher disagreement generally implies a larger fraction of investors taking offsetting positions, which tends to increase trading activity; we therefore include turnover ($Turnover$) as a quantity-based proxy for disagreement. In addition, heterogeneous interpretations of earnings news can translate into greater dispersion in price impacts and trading demands, leading to higher idiosyncratic volatility ($IVOL$).
We include bid--ask spreads ($Spread$) as a proxy for market-wide information asymmetry. 

To focus on the earnings-announcement response, we construct event-window changes by comparing the post-announcement window to a pre-announcement benchmark. For each firm $i$ and earnings-announcement month $t$, we construct changes in disagreement and market outcomes by comparing the announcement month and the subsequent two months with the two months preceding the announcement:
\begin{equation}
\Delta Y_{i,t}
=
\overline{Y}_{i,post}
-
\overline{Y}_{i,pre},
\end{equation}
where $Y$ denotes one of the six outcomes described above ($AnalystDispersion$, $DO$, $IA$, $Turnover$, $IVOL$, and $Spread$). $\overline{Y}_{i,post}$ denotes the average level of $Y$ over the announcement month and the subsequent two months, and $\overline{Y}_{i,pre}$ denotes the average over the two months preceding the announcement month. This construction isolates how the outcomes change after the earnings information is released relative to the firm’s own recent baseline. We then estimate the following DID-style specification:
\begin{equation}
\Delta Y_{i,t}
=
\alpha
+
\beta\, PostGPT_{t}
+
\Gamma' X_{i,t-1}
+
\mu_i
+
\varepsilon_{i,t},
\end{equation}
where $PostGPT_t$ equals one for December 2022 and later and zero otherwise, $X_{i,t-1}$ includes standard firm controls, and $\mu_i$ denotes firm fixed effects. This construction is analogous to a DID comparison. The first difference compares the post-announcement window with the firm’s own pre-announcement benchmark, while the second compares this event-window response across the pre- and post-ChatGPT periods. Standard errors are two-way clustered by firm and date, and the sample spans December 2020 through November 2024, covering two years before and two years after the release of ChatGPT.

Table~\ref{tab:post_chatgpt_market_outcomes} reports the main results in two panels. Panel A focuses on disagreement and information asymmetry. The coefficients on $PostGPT_t$ are positive and significant for both $\Delta AnalystDispersion$ and $\Delta DO$, indicating that, after the release of ChatGPT, earnings announcements generate larger post--pre increases in investor disagreement. In contrast, the coefficient on $\Delta IA$ is negative and significant, suggesting that information asymmetry declines more after earnings announcements in the post-ChatGPT period. Panel B examines liquidity and trading outcomes. The coefficients on $PostGPT_t$ are positive and significant for $\Delta Turnover$ and $\Delta IVOL$, consistent with stronger trading responses and greater idiosyncratic volatility around earnings announcements. The coefficient on $\Delta Spread$ is negative but statistically insignificant, so the spread result does not indicate a significant deterioration in market liquidity.

Overall, the broad U.S. market evidence is consistent with our micro findings. In the age of AI, investors can process more information, which may improve market efficiency by reducing information frictions and information asymmetry while also increasing investor belief dispersion.

\section{Conclusion}

This paper studies the formation of disagreement in AI-assisted information processing. Generative AI lowers the cost of acquiring and interpreting firm-specific information, so one might expect investors to move toward more similar beliefs. Our evidence shows that this prediction is incomplete: GAI affects disagreement not only through the information it provides, but also through the information dimensions users choose to pursue.

Using granular multi-round user--GAI conversation data, we document that disagreement rises as conversations progress. User tone becomes more dispersed across investors and more extreme within conversations. The increase is driven by between-topic dispersion, while within-topic dispersion declines. Thus, investors who examine the same dimension of a firm become more aligned, whereas investors who examine different dimensions move further apart. This post-interaction disagreement is economically meaningful: initial-round dispersion does not predict future abnormal log trading volume, but dispersion measured after GAI interaction does.

We then show that this pattern is not simply a result of noisy or uninformative AI output. GAI answers enter users' subsequent expressed beliefs, and GAI-answer tone predicts future stock returns whereas user-prompt tone does not. Conditional on a given topic, GAI-answer tone also becomes less dispersed across responses as conversations progress. The central tension is therefore that GAI appears to improve information processing within chosen topics, yet aggregate belief convergence does not follow.

The resolution lies in information choice. Topic selection is highly persistent, and continued interaction does not mechanically generate stronger return signals. Users often continue along already activated information paths even when alternative dimensions may contain additional value-relevant information. In broader U.S. market evidence, earnings announcements after ChatGPT's release are followed by larger increases in analyst forecast dispersion and machine-measured difference of opinion, while information asymmetry declines. Taken together, the evidence shows that improved information processing and greater disagreement can coexist. GAI helps investors process information within the dimensions they choose, but heterogeneous and path-dependent information choice shapes the disagreement that matters for trading and market outcomes.
\clearpage
\begingroup
\setstretch{1.1}  
\bibliographystyle{apalike}
\bibliography{references}
\endgroup

\clearpage

\section*{Tables and Figures}

\clearpage

\clearpage

\clearpage

\clearpage

\begin{table}[!htbp]
\centering
\caption{Sample Selection}
\label{tab:sample_selection}
\begin{minipage}{\linewidth}
\footnotesize
\setstretch{1.05}
This table reports query retention rates relative to the baseline sample after excluding API-based and multimodal queries, queries unrelated to capital markets, and queries without clearly distinguishable topic content.
\end{minipage}
\par\vspace{0.75em}
\small
\setlength{\tabcolsep}{5pt}
\renewcommand{\arraystretch}{1.10}
\begin{tabularx}{0.98\linewidth}{@{}X>{\centering\arraybackslash}p{2.8cm}@{}}
\toprule
Sample-selection criterion & Retention rate \\
\midrule
Baseline query sample & 100.00\% \\
Exclude queries submitted on non-trading days & 75.37\% \\
Retain the first conversation within each user--firm--date & 66.06\% \\
Retain conversations with at least two valid rounds & 31.66\% \\
Retain Shanghai and Shenzhen A-shares with normal trading status and complete regression variables & 29.02\% \\
Retain firm--dates with at least two users for the dispersion calculation & 16.89\% \\
\bottomrule
\end{tabularx}
\end{table}

\clearpage

\begin{table}[htbp]
\caption{Summary Statistics}
\label{tab:descriptive_statistics}
\begin{minipage}{\linewidth}
\footnotesize
This table reports descriptive statistics for the variables used in the empirical analysis after applying the corresponding sample restrictions, missing-value requirements, and winsorization used in the regressions. Panel A presents the main firm--date--round dispersion variables and associated conversation--round text measures. Panel B presents conversation-level variables used in the human-tone-updating analysis and prompt-level tone variables used in the return-prediction analysis. Panel C reports firm--date control variables. Panel D reports major variables from the U.S. equity market. The sample period for Panels A--C spans September 1, 2024 through December 31, 2024, while the sample period for Panel D spans December 2020 through November 2024.
\end{minipage} 

\vspace{2mm}
\renewcommand{\arraystretch}{1.05} 

\footnotesize
\centering
\resizebox{\linewidth}{!}{%
\begin{tabular}{lccccc}
\toprule
 & N & Mean & SD & P10 & P90 \\
\midrule

\textbf{Panel A: Dispersion Panel Variables} \\
$Dispersion_{i,t,r}$
& 22{,}749 & 13.085 & 18.580 & 0.018 & 46.376 \\
$Dispersion^{Within}_{i,t,r}$ 
& 22{,}749 & 3.117 & 9.195 & 0.000 & 11.697 \\
$Dispersion^{Between}_{i,t,r}$
& 22{,}749 & 11.044 & 17.057 & 0.005 & 43.551 \\
$LengthSD^{Human}_{i,t,r}$        & 22{,}749 & 0.014 & 0.028 & 0.001 & 0.045 \\
$ReadabilitySD^{Human}_{i,t,r}$   & 22{,}749 & 0.110 & 0.073 & 0.023 & 0.208 \\
$LengthSD^{GAI}_{i,t,r}$          & 22{,}749 & 0.066 & 0.040 & 0.015 & 0.119 \\
$ReadabilitySD^{GAI}_{i,t,r}$     & 22{,}749 & 0.057 & 0.040 & 0.012 & 0.108 \\
$|Tone^{Human}_{i,t,c,r}|$
& 151{,}947 & 11.280 & 28.095 & 0.021 & 57.008 \\
$Length^{Human}_{i,t,c,r}$        & 151{,}947 & 0.018 & 0.036 & 0.004 & 0.030 \\
$Readability^{Human}_{i,t,c,r}$   & 151{,}947 & 0.643 & 0.184 & 0.400 & 0.857 \\[0.3em]

\textbf{Panel B: Firm-Date-Conversation Variables} \\
$Tone^{Human}_{i,t,c,r=2}$         & 50{,}649 & 0.024 & 0.310 & $-$0.006 & 0.096 \\
$Tone^{GAI}_{i,t,c,r=1}$           & 50{,}649 & 0.222 & 0.360 & $-$0.142 & 0.715 \\
$Tone^{Human}_{i,t,c,r=1}$         & 50{,}649 & 0.012 & 0.279 & $-$0.003 & 0.019 \\
$Length^{Human}_{i,t,c,r=1}$       & 50{,}649 & 0.018 & 0.036 & 0.004 & 0.031 \\
$Readability^{Human}_{i,t,c,r=1}$  & 50{,}649 & 0.631 & 0.195 & 0.333 & 0.846 \\
$Length^{GAI}_{i,t,c,r=1}$         & 50{,}649 & 0.216 & 0.098 & 0.074 & 0.334 \\
$Readability^{GAI}_{i,t,c,r=1}$    & 50{,}649 & 0.695 & 0.086 & 0.585 & 0.798 \\
$Tone^{GAI}_{i,t,c,r}$             & 142{,}744 & 0.227 & 0.373 & $-$0.155 & 0.739 \\
$Tone^{Human}_{i,t,c,r}$           & 142{,}744 & 0.014 & 0.306 & $-$0.006 & 0.046 \\[0.3em]
\textbf{Panel C: Firm-Date Variables} \\
$Reversal_{i,t}$       & 29{,}170 & 0.147 & 0.260 & $-$0.077 & 0.446 \\
$Momentum_{i,t}$       & 29{,}170 & $-$0.004 & 0.357 & $-$0.374 & 0.411 \\
$LnSize_{i,t}$         & 29{,}170 & 16.793 & 1.429 & 15.110 & 18.795 \\
$Turnover_{i,t}$       & 29{,}170 & 0.043 & 0.048 & 0.006 & 0.108 \\
$BM_{i,t}$             & 29{,}170 & 0.674 & 1.197 & 0.136 & 1.205 \\
$News_{i,t}$           & 29{,}170 & 0.184 & 0.507 & 0.000 & 1.000 \\[0.3em]

\textbf{Panel D: U.S. Equity Market Variables} \\
$\Delta AnalystDispersion_{i,t}$
& 13{,}398 & $-$1.290 & 23.368 & -9.609&       6.095\\
$\Delta Turnover_{i,t}$
& 13{,}398 & 0.868 & 7.249 & -5.736&       8.125\\
$\Delta IVOL_{i,t}$
& 13{,}398 & 0.165 & 0.651 &    -0.535&       0.922\\
$\Delta Spread_{i,t}$
& 13{,}398 & 0.696 & 23.752 & -27.920&      28.651\\
$\Delta DO_{i,t}$
& 13{,}398 & $-$1.951 & 18.281 & -25.105&      19.230\\
$\Delta IA_{i,t}$
& 13{,}398 & 0.458 & 4.141 & -4.281&       5.334\\
$PostGPT_{i,t}$
& 13{,}398 & 0.553 & 0.497 & 0.000 & 1.000 \\
$Reversal_{i,t}$
& 13{,}398 & 0.005 & 0.110 & -0.125&       0.142\\
$Momentum_{i,t}$
& 13{,}398 & 0.231 & 0.567 &  -0.329&       0.888\\
$LnSize_{i,t}$
& 13{,}398 & 8.356 & 1.669 &  6.307&      10.729\\
$Turnover_{i,t}$
& 13{,}398 & 18.283 & 14.320 &  6.651&      34.031\\
$BM_{i,t}$
& 13{,}398 & 0.450 & 0.386 &   0.082&       0.952\\
\bottomrule
\end{tabular}%
}
\end{table}
\clearpage

\begin{table}[htbp]
\centering
\caption{Differences in User Tone Dispersion across Conversation Rounds}
\label{tab:ttest_totaldisp_twoheaders}
\begin{threeparttable}
\begin{minipage}{\linewidth}
\footnotesize
\setstretch{1.05}
This table reports univariate difference-in-means tests for investor tone disagreement across conversation rounds in GAI conversations. The dependent variable is $Dispersion$, measured at the firm--date--round level. For each panel, the columns report the average dispersion for each round and the difference between the two rounds. The standard error of the difference in means from a two-sample \textit{t}-test is reported in parentheses. ***, **, and * denote statistical significance at the 1\%, 5\%, and 10\% levels, respectively.
\end{minipage}

\vspace{0.75em}
\begin{adjustbox}{max width=\textwidth}
\begin{tabularx}{\linewidth}{X>{\centering\arraybackslash}p{3.6cm}>{\centering\arraybackslash}p{3.6cm}>{\centering\arraybackslash}p{3.6cm}}
\toprule
& \multicolumn{2}{c}{Mean dispersion} & \\
\cmidrule(lr){2-3}
Comparison & Initial round & Comparison round & Difference \\
\midrule
\multicolumn{4}{l}{\textbf{Panel A. Round 2 versus Round 1}} \\
$R_2-R_1$ & 11.639 & 13.540 & 1.901$^{***}$ \\
& & & (0.297) \\
\addlinespace[0.65em]
\multicolumn{4}{l}{\textbf{Panel B. Final round versus Round 1}} \\
$R_{Last}-R_1$ & 11.639 & 14.076 & 2.437$^{***}$ \\
& & & (0.299) \\
\bottomrule
\end{tabularx}
\end{adjustbox}
\end{threeparttable}
\end{table}

\clearpage

\begin{table}[!htbp]
\centering
\caption{Human Belief Dispersion across Conversation Rounds}
\footnotesize
\label{tab:GAIandUserDisagreement}
\setlength{\tabcolsep}{3pt}
\renewcommand{\arraystretch}{0.78}
\begin{minipage}{\linewidth}
\footnotesize
\setstretch{1.10}
This table reports panel regression results on how user disagreement evolves with GAI use across conversation rounds using Equation~\ref{eq:baseline_dispersion}. Panel A uses $Dispersion$, measured at the firm--date--round level, and restricts the sample to firm--date observations with at least two distinct users. Panel B uses $|Tone^{Human}|$, measured at the conversation--round level, and uses the full sample of 50,649 conversations, including firm--date observations with a single user. In each panel, Columns (1)--(2) compare Round~2 with Round~1 using $D^{Round2}$, while Columns (3)--(4) compare the final round with Round~1 using $D^{Final}$. Controls include prompt length, prompt readability, firm characteristics $Reversal$, $Momentum$, $LnSize$, $Turnover$, $BM$, and $News$. Fixed effects are indicated at the bottom of each panel. Standard errors are two-way clustered by firm and date and are reported in parentheses. ***, **, and * denote significance at the 1\%, 5\%, and 10\% levels.
\end{minipage}
\par\vspace{0.75em}
\begin{adjustbox}{max width=\linewidth, max totalheight=0.82\textheight, keepaspectratio}
\begin{minipage}{\linewidth}
\centering
\begin{tabularx}{\linewidth}{p{4cm} *{4}{>{\centering\arraybackslash}X}}
\toprule
\multicolumn{5}{l}{\textbf{Panel A. Dispersion at the Firm--Date--Round Level}} \\
\midrule
& \multicolumn{4}{c}{$Dispersion_{i,t,r}$} \\
\cmidrule(lr){2-5}
& (1) & (2) & (3) & (4) \\
\midrule
$D^{Round2}_{i,t,r}$ & 1.901$^{***}$ & 1.916$^{***}$ & & \\
& (0.219) & (0.217) & & \\
$D^{Final}_{i,t,r}$ & & & 2.437$^{***}$ & 2.448$^{***}$ \\
& & & (0.224) & (0.224) \\
$LengthSD^{Human}_{i,t,r}$ & & 79.083$^{***}$ & & 80.786$^{***}$ \\
& & (6.572) & & (6.442) \\
$ReadabilitySD^{Human}_{i,t,r}$ & & -1.850 & & -0.286 \\
& & (2.305) & & (2.396) \\
\midrule
Firm Controls & No & Yes & No & Yes \\
Firm FE & No & Yes & No & Yes \\
Date FE & No & Yes & No & Yes \\
\# of Obs & 15,166 & 15,166 & 15,166 & 15,166 \\
$R^{2}$ & 0.003 & 0.159 & 0.004 & 0.158 \\
\bottomrule
\end{tabularx}

\vspace{1.5mm}
\begin{tabularx}{\linewidth}{p{4cm} *{4}{>{\centering\arraybackslash}X}}
\multicolumn{5}{l}{\textbf{Panel B. Dispersion at the Individual-Conversation Level}} \\
\midrule
& \multicolumn{4}{c}{$|Tone^{Human}_{i,t,c,r}|$} \\
\cmidrule(lr){2-5}
& (1) & (2) & (3) & (4) \\
\midrule
$D^{Round2}_{i,t,c,r}$ & 2.046$^{***}$ & 1.667$^{***}$ & & \\
& (0.165) & (0.198) & & \\
$D^{Final}_{i,t,c,r}$ & & & 2.397$^{***}$ & 1.906$^{***}$ \\
& & & (0.164) & (0.205) \\
$Length^{Human}_{i,t,c,r}$ & & 89.601$^{***}$ & & 85.408$^{***}$ \\
& & (7.714) & & (7.874) \\
$Readability^{Human}_{i,t,c,r}$ & & 8.151$^{***}$ & & 8.382$^{***}$ \\
& & (0.999) & & (0.924) \\
\midrule
Firm Controls & No & Yes & No & Yes \\
Firm FE & No & Yes & No & Yes \\
Date FE & No & Yes & No & Yes \\
User FE & No & Yes & No & Yes \\
Topic FE & No & Yes & No & Yes \\
\# of Obs & 101,298 & 101,298 & 101,298 & 101,298 \\
$R^{2}$ & 0.001 & 0.564 & 0.002 & 0.550 \\
\bottomrule
\end{tabularx}
\end{minipage}
\end{adjustbox}
\end{table}

\clearpage

\begin{table}[!htbp]
\centering
\caption{Within-Topic versus Between-Topic Dispersion}
\label{tab:within_and_across}
\footnotesize
\setlength{\tabcolsep}{2.4pt}
\renewcommand{\arraystretch}{0.84}
\begin{minipage}{\linewidth}
\footnotesize
\setstretch{1.10}
This table reports panel regression results on how within-topic and between-topic user disagreement evolve with GAI use, as specified in Equation~\ref{eq:within_between}. Columns (1)--(4) compare Round~2 with Round~1, and Columns (5)--(8) compare the final round with Round~1. The dependent variables are $Dispersion^{Within}_{i,t,r}$ and $Dispersion^{Between}_{i,t,r}$, both measured at the firm--date--round level. Control variables include the standard deviations of prompt length and prompt readability, firm characteristics $Reversal$, $Momentum$, $LnSize$, $Turnover$, $BM$, and $News$. Even-numbered columns include both firm and date fixed effects, as indicated at the bottom of the table. Standard errors are two-way clustered by firm and date and are reported in parentheses. ***, **, and * denote statistical significance at the 1\%, 5\%, and 10\% levels, respectively.
\end{minipage}
\par\vspace{0.75em}
\resizebox{\linewidth}{!}{%
\begin{tabular}{lcccccccc}
\toprule
& \multicolumn{4}{c}{Round 2 versus Round 1} & \multicolumn{4}{c}{Final round versus Round 1} \\
\cmidrule(lr){2-5}\cmidrule(lr){6-9}
& \multicolumn{2}{c}{$Dispersion^{Within}_{i,t,r}$} & \multicolumn{2}{c}{$Dispersion^{Between}_{i,t,r}$}
& \multicolumn{2}{c}{$Dispersion^{Within}_{i,t,r}$} & \multicolumn{2}{c}{$Dispersion^{Between}_{i,t,r}$} \\
\cmidrule(lr){2-3}\cmidrule(lr){4-5}\cmidrule(lr){6-7}\cmidrule(lr){8-9}
& (1) & (2) & (3) & (4) & (5) & (6) & (7) & (8) \\
\midrule
$D^{Round2}_{i,t,r}$ & -0.300$^{**}$ & -0.279$^{**}$ & 2.175$^{***}$ & 2.190$^{***}$ & & & & \\
& (0.121) & (0.123) & (0.187) & (0.183) & & & & \\
$D^{Final}_{i,t,r}$ & & & & & -0.282$^{**}$ & -0.253$^{*}$ & 2.694$^{***}$ & 2.696$^{***}$ \\
& & & & & (0.131) & (0.131) & (0.203) & (0.204) \\
$LengthSD^{Human}_{i,t,r}$ & & 16.164$^{***}$ & & 69.844$^{***}$ & & 16.654$^{***}$ & & 71.305$^{***}$ \\
& & (2.983) & & (6.157) & & (2.554) & & (6.146) \\
$ReadabilitySD^{Human}_{i,t,r}$ & & 1.801$^{*}$ & & -1.480 & & 3.260$^{***}$ & & -1.080 \\
& & (0.999) & & (2.019) & & (1.099) & & (2.046) \\
$Reversal_{i,t}$ & & 3.176$^{***}$ & & 1.975 & & 3.047$^{***}$ & & 2.327 \\
& & (1.061) & & (2.149) & & (1.053) & & (2.046) \\
$Momentum_{i,t}$ & & 1.139 & & 2.423 & & 0.613 & & 2.962 \\
& & (0.989) & & (2.073) & & (0.936) & & (2.060) \\
$LnSize_{i,t}$ & & 1.849 & & -2.749 & & 1.143 & & -4.175 \\
& & (1.651) & & (3.232) & & (1.787) & & (3.064) \\
$Turnover_{i,t}$ & & 0.433 & & 9.558 & & 3.550 & & 11.168 \\
& & (6.345) & & (12.412) & & (6.064) & & (11.284) \\
$BM_{i,t}$ & & 1.365 & & 1.432 & & 1.677$^{**}$ & & 0.862 \\
& & (1.044) & & (1.337) & & (0.767) & & (1.345) \\
$News_{i,t}$ & & 0.096 & & -0.665$^{*}$ & & 0.095 & & -0.458 \\
& & (0.165) & & (0.351) & & (0.185) & & (0.357) \\
Constant & 3.312$^{***}$ & -32.371 & 9.421$^{***}$ & 55.058 & 3.312$^{***}$ & -20.419 & 9.421$^{***}$ & 80.855 \\
& (0.257) & (29.634) & (0.261) & (56.714) & (0.257) & (32.067) & (0.261) & (54.128) \\
\midrule
Firm FE & No & Yes & No & Yes & No & Yes & No & Yes \\
Date FE & No & Yes & No & Yes & No & Yes & No & Yes \\
\# of Obs & 15,166 & 15,166 & 15,166 & 15,166 & 15,166 & 15,166 & 15,166 & 15,166 \\
$R^{2}$ & 0.000 & 0.163 & 0.004 & 0.142 & 0.000 & 0.161 & 0.006 & 0.143 \\
\bottomrule
\end{tabular}
}
\end{table}

\clearpage

\begin{table}[!htbp]
\centering
\caption{Dispersion and Abnormal Trading Volume}
\label{tab:dispersion_abnormal_log_volume}
\footnotesize
\setlength{\tabcolsep}{3pt}
\renewcommand{\arraystretch}{1.05}
\begin{minipage}{\linewidth}
\footnotesize
\setstretch{1.05}
This table reports firm--date-level panel regression results on the relation between user-tone dispersion and future abnormal log trading volume \citep{cookson2020don}. Panels A, B, and C use user-tone dispersion measured in Round~1, Round~2, and the final round, respectively. Within each panel, the dependent variables are abnormal log trading volume over $[t,t+1]$, $[t,t+2]$, $[t,t+3]$, and $[t,t+5]$, abbreviated as $AbLogVolume$. Abnormal log trading volume is measured relative to the stock's historical benchmark over $[t-60,t-1]$ and is expressed in log points. Control variables include $Reversal$, $Momentum$, $LnSize$, $Turnover$, $BM$, and $News$. The common controls and fixed effects reported after Panel C apply to all panels and columns. Standard errors are two-way clustered by firm and date and are reported in parentheses. ***, **, and * denote statistical significance at the 1\%, 5\%, and 10\% levels, respectively.
\end{minipage}
\par\vspace{0.75em}

\begin{tabularx}{\linewidth}{p{4cm} *{4}{>{\centering\arraybackslash}X}}
\toprule
& \shortstack{$AbLogVolume_i$\\$[t,t+1]$}
& \shortstack{$AbLogVolume_i$\\$[t,t+2]$}
& \shortstack{$AbLogVolume_i$\\$[t,t+3]$}
& \shortstack{$AbLogVolume_i$\\$[t,t+5]$} \\
\cmidrule(lr){2-2}\cmidrule(lr){3-3}\cmidrule(lr){4-4}\cmidrule(lr){5-5}
& (1) & (2) & (3) & (4) \\
\midrule
\multicolumn{5}{l}{\textbf{Panel A. Dispersion Measured in Round 1}} \\
\addlinespace[0.2em]
$Dispersion^{Human}_{i,t,r=1}$ & 0.003 & 0.013 & 0.021 & 0.018 \\
& (0.034) & (0.034) & (0.032) & (0.031) \\
\# of Obs & 7{,}438 & 7{,}438 & 7{,}438 & 7{,}438 \\
$R^{2}$ & 0.729 & 0.748 & 0.757 & 0.769 \\
\addlinespace[0.4em]
\midrule
\multicolumn{5}{l}{\textbf{Panel B. Dispersion Measured in Round 2}} \\
\addlinespace[0.2em]
$Dispersion^{Human}_{i,t,r=2}$ & 0.079$^{**}$ & 0.072$^{**}$ & 0.075$^{**}$ & 0.065$^{**}$ \\
& (0.033) & (0.031) & (0.029) & (0.028) \\
\# of Obs & 7{,}438 & 7{,}438 & 7{,}438 & 7{,}438 \\
$R^{2}$ & 0.730 & 0.748 & 0.758 & 0.769 \\
\addlinespace[0.4em]
\midrule
\multicolumn{5}{l}{\textbf{Panel C. Dispersion Measured in the Final Round}} \\
\addlinespace[0.2em]
$Dispersion^{Human}_{i,t,r=-1}$ & 0.066$^{**}$ & 0.071$^{**}$ & 0.075$^{***}$ & 0.063$^{**}$ \\
& (0.030) & (0.027) & (0.025) & (0.025) \\
\# of Obs & 7{,}438 & 7{,}438 & 7{,}438 & 7{,}438 \\
$R^{2}$ & 0.729 & 0.748 & 0.758 & 0.769 \\
\midrule
Controls & Yes & Yes & Yes & Yes \\
Firm FE & Yes & Yes & Yes & Yes \\
Date FE & Yes & Yes & Yes & Yes \\
\bottomrule
\end{tabularx}
\end{table}

\clearpage

\begin{table}[!htbp]
\centering
\caption{GAI Answer and Human Tone Updating}
\label{tab:GAI_human_updating}
\footnotesize
\setlength{\tabcolsep}{3pt}
\renewcommand{\arraystretch}{0.86}
\begin{minipage}{\linewidth}
\footnotesize
\setstretch{1.05}
This table reports panel regression results on how user tone in Round~2 within the same conversation is associated with the tone embedded in the Round~1 GAI answer, as specified in Equation~\ref{eq:human_update_gai}. Because this analysis does not require the construction of firm--date-level dispersion, the sample includes observations from firm--dates with only one user. The dependent variable is $Tone^{Human}_{i,t,c,r=2}$. The key independent variable is Round~1 GAI tone, $Tone^{GAI}_{i,t,c,r=1}$. All columns control for Round~1 user tone, $Tone^{Human}_{i,t,c,r=1}$. Columns (2)--(4) additionally control for prompt and answer characteristics and firm characteristics. Columns (3)--(4) include firm and date fixed effects, and Column (4) further includes topic fixed effects. Standard errors are two-way clustered by firm and date and are reported in parentheses. ***, **, and * denote statistical significance at the 1\%, 5\%, and 10\% levels, respectively.
\end{minipage}
\par\vspace{0.75em}
\begin{adjustbox}{max width=\linewidth}
\begin{tabularx}{\linewidth}{p{3cm} *{4}{>{\centering\arraybackslash}X}}
\toprule
& \multicolumn{4}{c}{$Tone^{Human}_{i,t,c,r=2}$} \\
\cmidrule(lr){2-5}
& (1) & (2) & (3) & (4) \\
\midrule
$Tone^{GAI}_{i,t,c,r=1}$ & 0.049$^{***}$ & 0.063$^{***}$ & 0.057$^{***}$ & 0.058$^{***}$ \\
& (0.005) & (0.005) & (0.005) & (0.005) \\
$Tone^{Human}_{i,t,c,r=1}$ & 0.364$^{***}$ & 0.347$^{***}$ & 0.337$^{***}$ & 0.332$^{***}$ \\
& (0.015) & (0.013) & (0.012) & (0.012) \\
$Length^{Human}_{i,t,c,r=1}$ & & 0.355$^{***}$ & 0.396$^{***}$ & 0.417$^{***}$ \\
& & (0.074) & (0.044) & (0.045) \\
$Readability^{Human}_{i,t,c,r=1}$ & & 0.014$^{**}$ & 0.011$^{*}$ & 0.008 \\
& & (0.006) & (0.006) & (0.006) \\
$Length^{GAI}_{i,t,c,r=1}$ & & -0.138$^{***}$ & -0.098$^{***}$ & -0.097$^{***}$ \\
& & (0.021) & (0.014) & (0.014) \\
$Readability^{GAI}_{i,t,c,r=1}$ & & -0.036$^{**}$ & -0.041$^{**}$ & -0.036$^{**}$ \\
& & (0.016) & (0.016) & (0.017) \\
$Reversal_{i,t}$ & & 0.016$^{**}$ & -0.001 & -0.003 \\
& & (0.007) & (0.016) & (0.016) \\
$Momentum_{i,t}$ & & 0.004 & -0.006 & -0.006 \\
& & (0.007) & (0.015) & (0.015) \\
$LnSize_{i,t}$ & & -0.004$^{***}$ & 0.038 & 0.037 \\
& & (0.001) & (0.024) & (0.024) \\
$Turnover_{i,t}$ & & 0.228$^{***}$ & -0.034 & -0.038 \\
& & (0.047) & (0.086) & (0.087) \\
$BM_{i,t}$ & & -0.000 & 0.012 & 0.014 \\
& & (0.003) & (0.027) & (0.027) \\
$News_{i,t}$ & & 0.015 & 0.005 & 0.006 \\
& & (0.009) & (0.004) & (0.004) \\
Constant & 0.009$^{***}$ & 0.101$^{***}$ & -0.642 & -0.623 \\
& (0.003) & (0.027) & (0.422) & (0.421) \\
\midrule
Firm FE & No & No & Yes & Yes \\
Date FE & No & No & Yes & Yes \\
Topic FE & No & No & No & Yes \\
\# of Obs & 50,649 & 50,649 & 50,196 & 50,196 \\
$R^{2}$ & 0.125 & 0.131 & 0.190 & 0.192 \\
\bottomrule
\end{tabularx}
\end{adjustbox}
\end{table}

\clearpage

\begin{table}[!htbp]
\centering
\caption{GAI Answer Tone and Future Stock Returns}
\label{tab:GAI_stock_return}
\footnotesize
\setlength{\tabcolsep}{3pt}
\renewcommand{\arraystretch}{0.86}
\begin{minipage}{\linewidth}
\small
\setstretch{1.05}
This table reports prompt-level panel regression results on the predictive relation between the tone embedded in GAI answers and future stock returns, using the first query round of each conversation. This sample does not require at least two distinct users within a firm--date. The dependent variables are $Ret_{i,t,t+1}$, $Ret_{i,t,t+2}$, $Ret_{i,t,t+3}$, and $Ret_{i,t,t+5}$ in Columns (1)--(4), respectively. The key independent variable is $Tone^{GAI}_{i,t,c,r=1}$. Human tone is included as an additional control. Other control variables include $Reversal$, $Momentum$, $LnSize$, $Turnover$, $BM$, and $News$. All specifications include firm, date, and topic fixed effects, as indicated at the bottom of the table. Standard errors are two-way clustered by firm and date and are reported in parentheses. ***, **, and * denote statistical significance at the 1\%, 5\%, and 10\% levels, respectively.
\end{minipage}
\par\vspace{0.75em}
\begin{adjustbox}{max width=\linewidth}
\begin{tabularx}{\linewidth}{p{3cm} *{4}{>{\centering\arraybackslash}X}}
\toprule
& $Ret_{i,t,t+1}$ & $Ret_{i,t,t+2}$ & $Ret_{i,t,t+3}$ & $Ret_{i,t,t+5}$ \\
\cmidrule(lr){2-2}\cmidrule(lr){3-3}\cmidrule(lr){4-4}\cmidrule(lr){5-5}
& (1) & (2) & (3) & (4) \\
\midrule
$Tone^{GAI}_{i,t,c,r=1}$ & 0.063 & 0.162$^{**}$ & 0.194$^{**}$ & 0.139 \\
& (0.045) & (0.071) & (0.089) & (0.090) \\
$Tone^{Human}_{i,t,c,r=1}$ & 0.011 & -0.051 & -0.057 & -0.055 \\
& (0.053) & (0.069) & (0.093) & (0.130) \\
$Reversal_{i,t}$ & -0.185 & -0.189 & -0.050 & 0.934 \\
& (0.907) & (1.263) & (1.444) & (1.761) \\
$Momentum_{i,t}$ & -1.177$^{**}$ & -2.092$^{**}$ & -2.939$^{**}$ & -3.356$^{**}$ \\
& (0.561) & (0.922) & (1.214) & (1.490) \\
$LnSize_{i,t}$ & -4.792$^{***}$ & -11.003$^{***}$ & -18.401$^{***}$ & -30.405$^{***}$ \\
& (0.919) & (1.566) & (2.289) & (3.335) \\
$Turnover_{i,t}$ & -7.668$^{*}$ & -6.592 & -2.789 & 4.913 \\
& (4.192) & (6.638) & (8.751) & (11.143) \\
$BM_{i,t}$ & 0.348 & 0.107 & -0.131 & -0.329 \\
& (0.277) & (0.590) & (0.810) & (1.250) \\
$News_{i,t}$ & 0.248$^{***}$ & 0.226$^{*}$ & 0.115 & 0.166 \\
& (0.070) & (0.115) & (0.132) & (0.142) \\
Constant & 84.630$^{***}$ & 194.540$^{***}$ & 325.199$^{***}$ & 536.820$^{***}$ \\
& (16.182) & (27.658) & (40.544) & (59.152) \\
\midrule
Firm FE & Yes & Yes & Yes & Yes \\
Date FE & Yes & Yes & Yes & Yes \\
Topic FE & Yes & Yes & Yes & Yes \\
\# of Obs & 50,196 & 50,196 & 50,196 & 50,196 \\
$R^{2}$ & 0.357 & 0.415 & 0.467 & 0.540 \\
\bottomrule
\end{tabularx}
\end{adjustbox}
\end{table}

\clearpage
\begin{table}[!htbp]
\centering
\caption{Conditional Response Noise in GAI Answers}
\label{tab:within_sd_ai}
\footnotesize
\setlength{\tabcolsep}{5pt}
\renewcommand{\arraystretch}{0.92}
\begin{minipage}{\linewidth}
\footnotesize
\setstretch{1.10}
This table reports panel regression results on how conditional response noise in GAI answers evolves across conversation rounds. $ResponseNoise^{GAI}$ is defined as the within-topic dispersion of GAI-answer tone at the firm--date--round level. A higher value indicates that GAI answers provide more heterogeneous directional signals conditional on the same information topic and therefore proxies for lower signal precision. It is not a direct measure of factual errors or hallucinations. Column (1) compares Round~2 with Round~1 using $D^{Round2}$, while Column (2) compares the final round with Round~1 using $D^{Final}$. Controls include the standard deviations of prompt length and prompt readability, firm characteristics $Reversal$, $Momentum$, $LnSize$, $Turnover$, $BM$, and $News$. Both specifications include firm and date fixed effects. Standard errors are two-way clustered by firm and date and are reported in parentheses. ***, **, and * denote significance at the 1\%, 5\%, and 10\% levels, respectively.
\end{minipage}
\par\vspace{0.75em}
\begin{tabularx}{\linewidth}{p{5.5cm} *{2}{>{\centering\arraybackslash}X}}
\toprule
& \multicolumn{2}{c}{$ResponseNoise^{GAI}_{i,t,r}$} \\
\cmidrule(lr){2-3}
& (1) & (2) \\
\midrule
$D^{Round2}_{i,t,r}$
& -0.482$^{***}$ & \\
& (0.152) & \\
$D^{Final}_{i,t,r}$
& & -0.694$^{***}$ \\
& & (0.130) \\
$LengthSD^{Human}_{i,t,r}$
& 12.810$^{***}$ & 10.707$^{***}$ \\
& (3.948) & (3.778) \\
$ReadabilitySD^{Human}_{i,t,r}$
& 5.006$^{***}$ & 5.790$^{***}$ \\
& (1.333) & (1.368) \\
$Reversal_{i,t}$
& 2.964$^{**}$ & 2.180$^{*}$ \\
& (1.151) & (1.160) \\
$Momentum_{i,t}$
& 0.190 & -0.465 \\
& (1.246) & (1.234) \\
$LnSize_{i,t}$
& 3.150 & 3.698$^{*}$ \\
& (1.954) & (1.895) \\
$Turnover_{i,t}$
& -7.970 & -7.927 \\
& (6.264) & (6.476) \\
$BM_{i,t}$
& 0.756 & 1.920$^{*}$ \\
& (1.177) & (0.993) \\
$News_{i,t}$
& -0.053 & -0.052 \\
& (0.193) & (0.187) \\
Constant
& -52.002 & -63.029$^{*}$ \\
& (35.103) & (33.923) \\
\midrule
Firm FE & Yes & Yes \\
Date FE & Yes & Yes \\
\# of Obs & 15{,}166 & 15{,}166 \\
$R^{2}$ & 0.217 & 0.213 \\
\bottomrule
\end{tabularx}
\end{table}

\clearpage
\begin{table}[!htbp]
\centering
\caption{Human User Topic Persistence across Conversation Rounds}
\label{tab:HumanUserTopicPersistence}
\footnotesize
\setlength{\tabcolsep}{3pt}
\renewcommand{\arraystretch}{1.05}
\begin{minipage}{\linewidth}
\footnotesize
\setstretch{1.05}
This table reports Poisson pseudo-maximum-likelihood (PPML) regression results on human user topic persistence from Round~1 to Round~2. $Topic_{i,t,r,k}$ is an indicator equal to one if topic $k$ appears in round $r$ and zero otherwise. The dependent variable is $Topic_{i,t,r=2,k}$, and the key independent variable is $Topic_{i,t,r=1,k}$. Columns (1)--(4) progressively add prompt-level controls, firm characteristics, and firm and date fixed effects. Prompt-level controls include Round~1 prompt length and readability. Firm characteristics include $Reversal$, $Momentum$, $LnSize$, $Turnover$, $BM$, and $News$.  Panel A reports results for the full sample. Panel B restricts the sample to users with prior other-topic searching history, defined as users who asked about at least one topic different from the current conversation's Round~1 topic in an earlier conversation. The common controls and fixed effects reported after Panel B apply to both panels. Standard errors are two-way clustered by firm and date and are reported in parentheses. ***, **, and * denote significance at the 1\%, 5\%, and 10\% levels, respectively.
\end{minipage}
\par\vspace{0.75em}

\begin{tabularx}{\linewidth}{p{3cm} *{4}{>{\centering\arraybackslash}X}}
\toprule
& \multicolumn{4}{c}{$Topic_{i,t,r=2,k}$} \\
\cmidrule(lr){2-5}
& (1) & (2) & (3) & (4) \\
\midrule
\multicolumn{5}{l}{\textbf{Panel A. Full Sample}} \\
\addlinespace[0.2em]
$Topic_{i,t,r=1,k}$ & 2.282$^{***}$ & 2.282$^{***}$ & 2.282$^{***}$ & 2.283$^{***}$ \\
& (0.030) & (0.030) & (0.030) & (0.030) \\
\# of Obs & 759{,}735 & 759{,}735 & 759{,}735 & 759{,}735 \\
\addlinespace[0.4em]
\midrule
\multicolumn{5}{l}{\textbf{Panel B. Users with Prior Other-Topic Searching History}} \\
\addlinespace[0.2em]
$Topic_{i,t,r=1,k}$ & 2.110$^{***}$ & 2.110$^{***}$ & 2.110$^{***}$ & 2.113$^{***}$ \\
& (0.030) & (0.030) & (0.030) & (0.030) \\
\# of Obs & 179{,}670 & 179{,}670 & 179{,}670 & 179{,}670 \\
\midrule
Controls & No & Yes & Yes & Yes \\
Topic FE & Yes & Yes & Yes & Yes \\
Firm FE & No & No & No & Yes \\
Date FE & No & No & No & Yes \\
\bottomrule
\end{tabularx}
\end{table}

\clearpage
\begin{table}[!htbp]
\caption{GAI Answer Characteristics and Human Topic Persistence}
\label{tab:GAI_topic_stickiness}
\begin{minipage}{\linewidth}
\footnotesize
This table reports Poisson pseudo-maximum-likelihood (PPML) regression results on how Round~1 GAI answer characteristics are associated with human users' topic persistence from Round~1 to Round~2 within the same conversation, following Equation \eqref{eq:stickiness}. The dependent variable is $TopicPersistence_{i,t,c,r=2}$, an indicator equal to one if the topic in Round~2 is the same as the topic in Round~1, and zero otherwise. $Source^{GAI}_{i,t,c,r=1}$ is an indicator equal to one if the Round~1 GAI answer provides explicit cited sources. $SourceCount^{GAI}_{i,t,c,r=1}$ is the number of cited sources provided in the Round~1 GAI answer. Columns (1)--(2) examine the extensive margin of source provision, while Columns (3)--(4) restrict the sample to observations in which the Round~1 GAI answer provides at least one cited source and examine the intensive margin, namely the number of cited sources. $HardInfo_{i,t,c,r=1}$ is an indicator equal to one if the Round~1 topic is classified as hard-information intensive. Control variables include Round~1 GAI answer length and readability, firm characteristics including $Reversal$, $Momentum$, $LnSize$, $Turnover$, and $BM$, and $News$. Columns (2) and (4) include firm and date fixed effects. Standard errors are two-way clustered by firm and date and are reported in parentheses. ***, **, and * denote statistical significance at the 1\%, 5\%, and 10\% levels, respectively.
\end{minipage}

\vspace{3mm}
\centering
\footnotesize
\begin{tabularx}{\linewidth}{p{3cm} *{4}{>{\centering\arraybackslash}X}}
\toprule
& \multicolumn{4}{c}{$TopicPersistence_{i,t,r=2}$} \\
\cmidrule(lr){2-5}
& \multicolumn{2}{c}{Source Provision} & \multicolumn{2}{c}{Number of Cited Sources} \\
\cmidrule(lr){2-3}\cmidrule(lr){4-5}
& (1) & (2) & (3) & (4) \\
\midrule

$Source^{GAI}_{i,t,c,r=1}$
& -0.184$^{***}$ & -0.154$^{***}$ &  &  \\
& (0.020) & (0.014) &  &  \\

$SourceCount^{GAI}_{i,t,c,r=1}$
&  &  & -0.008$^{*}$ & -0.008$^{*}$ \\
&  &  & (0.004) & (0.004) \\

$HardInfo_{i,t,c,r=1}$
& 0.191$^{***}$ & 0.179$^{***}$ & 0.235$^{***}$ & 0.206$^{***}$ \\
& (0.023) & (0.016) & (0.026) & (0.018) \\

$Length^{GAI}_{i,t,c,r=1}$
& 0.199$^{*}$ & 0.023 & 0.412$^{**}$ & 0.145 \\
& (0.116) & (0.051) & (0.163) & (0.101) \\

$Readability^{GAI}_{i,t,c,r=1}$
& 0.098 & 0.066 & 0.344$^{***}$ & 0.312$^{***}$ \\
& (0.090) & (0.090) & (0.102) & (0.105) \\

$Reversal_{i,t}$
& -0.066 & -0.056 & -0.065$^{*}$ & -0.031 \\
& (0.040) & (0.058) & (0.039) & (0.064) \\

$Momentum_{i,t}$
& 0.042 & -0.023 & 0.012 & 0.007 \\
& (0.032) & (0.058) & (0.034) & (0.061) \\

$LnSize_{i,t}$
& 0.024$^{***}$ & 0.035 & 0.045$^{***}$ & -0.015 \\
& (0.008) & (0.089) & (0.008) & (0.096) \\

$Turnover_{i,t}$
& -0.375 & 0.466 & -0.283 & 0.492 \\
& (0.245) & (0.376) & (0.242) & (0.431) \\

$BM_{i,t}$
& 0.011$^{***}$ & 0.026 & 0.009$^{***}$ & -0.019 \\
& (0.002) & (0.052) & (0.003) & (0.068) \\

$News_{i,t}$
& -0.046 & -0.011 & -0.071 & -0.025 \\
& (0.042) & (0.018) & (0.044) & (0.019) \\

Constant
& -1.260$^{***}$ & -1.401 & -2.010$^{***}$ & -0.812 \\
& (0.170) & (1.581) & (0.179) & (1.737) \\

\midrule
Firm FE
& No & Yes & No & Yes \\
Date FE
& No & Yes & No & Yes \\
\# of Obs
& 50{,}649 & 50{,}649 & 38{,}084 & 38{,}084 \\
$R^{2}$
& 0.006 & 0.026 & 0.006 & 0.029 \\
\bottomrule
\end{tabularx}

\end{table}

\clearpage

\begin{table}[!htbp]
\centering
\caption{Differences in Return Predictability across Conversation Rounds}
\label{tab:return_predictability_rounds}
\label{tab:big_ret_predictions}
\footnotesize
\setlength{\tabcolsep}{3pt}
\renewcommand{\arraystretch}{0.86}
\begin{minipage}{\linewidth}
\small
\setstretch{1.05}
This table reports prompt-level interaction regressions testing whether the predictive power of GAI tone for future stock returns differs between the first and final conversation rounds. The dependent variables are $Ret_{i,t,t+1}$, $Ret_{i,t,t+2}$, $Ret_{i,t,t+3}$, and $Ret_{i,t,t+5}$ in Columns (1)--(4), respectively. $D^{Last}$ equals one for the final round and zero for the first round. The coefficient on $Tone^{GAI}\times D^{Last}$ measures the difference in GAI-tone return predictability between the two rounds. Control variables include $Tone^{Human}$, $Reversal$, $Momentum$, $LnSize$, $Turnover$, $BM$, and $News$. Standard errors are two-way clustered by firm and date and are reported in parentheses. ***, **, and * denote statistical significance at the 1\%, 5\%, and 10\% levels, respectively.
\end{minipage}
\par\vspace{0.75em}

\begin{adjustbox}{max width=\linewidth}
\begin{tabularx}{\linewidth}{p{3cm} *{4}{>{\centering\arraybackslash}X}}
\toprule
& $Ret_{i,t,t+1}$ & $Ret_{i,t,t+2}$ & $Ret_{i,t,t+3}$ & $Ret_{i,t,t+5}$ \\
\cmidrule(lr){2-2}\cmidrule(lr){3-3}\cmidrule(lr){4-4}\cmidrule(lr){5-5}
& (1) & (2) & (3) & (4) \\
\midrule
$Tone^{GAI}_{i,t,c,r}\times D^{Last}_{i,t,c,r}$ & -0.062 & -0.062 & -0.000 & 0.082 \\
& (0.046) & (0.059) & (0.069) & (0.090) \\
$Tone^{GAI}_{i,t,c,r}$ & 0.042 & 0.130$^{**}$ & 0.169$^{**}$ & 0.109 \\
& (0.040) & (0.065) & (0.079) & (0.078) \\
$D^{Last}_{i,t,c,r}$ & 0.015 & 0.015 & 0.001 & -0.019 \\
& (0.011) & (0.013) & (0.015) & (0.019) \\
$Tone^{Human}_{i,t,c,r}$ & 0.054 & 0.017 & -0.018 & 0.026 \\
& (0.044) & (0.058) & (0.068) & (0.085) \\
$Reversal_{i,t}$ & -0.184 & -0.185 & -0.048 & 0.933 \\
& (0.907) & (1.263) & (1.444) & (1.761) \\
$Momentum_{i,t}$ & -1.178$^{**}$ & -2.093$^{**}$ & -2.943$^{**}$ & -3.360$^{**}$ \\
& (0.560) & (0.921) & (1.214) & (1.490) \\
$LnSize_{i,t}$ & -4.789$^{***}$ & -10.999$^{***}$ & -18.397$^{***}$ & -30.401$^{***}$ \\
& (0.918) & (1.566) & (2.289) & (3.335) \\
$Turnover_{i,t}$ & -7.678$^{*}$ & -6.586 & -2.771 & 4.952 \\
& (4.187) & (6.632) & (8.747) & (11.142) \\
$BM_{i,t}$ & 0.346 & 0.105 & -0.128 & -0.323 \\
& (0.278) & (0.592) & (0.810) & (1.249) \\
$News_{i,t}$ & 0.248$^{***}$ & 0.225$^{*}$ & 0.114 & 0.164 \\
& (0.069) & (0.115) & (0.132) & (0.142) \\
Constant & 84.482$^{***}$ & 194.228$^{***}$ & 324.721$^{***}$ & 536.078$^{***}$ \\
& (16.150) & (27.617) & (40.497) & (59.078) \\
\midrule
Firm FE & Yes & Yes & Yes & Yes \\
Date FE & Yes & Yes & Yes & Yes \\
Topic FE & Yes & Yes & Yes & Yes \\
\# of Obs & 101{,}298 & 101{,}298 & 101{,}298 & 101{,}298 \\
$R^{2}$ & 0.363 & 0.419 & 0.470 & 0.543 \\
\bottomrule
\end{tabularx}
\end{adjustbox}
\end{table}

\clearpage

\begin{table}[htbp]
\caption{ChatGPT Release and U.S. Equity Market Outcomes}
\label{tab:post_chatgpt_market_outcomes}
\begin{minipage}{\linewidth}
\footnotesize
This table reports panel regression results from a DID-style specification examining whether the earnings-announcement response of investor disagreement and market outcomes changes after the release of ChatGPT. The dependent variables are changes in disagreement and stock market outcome measures, denoted by $\Delta Y$. Panel A reports disagreement-related outcomes, including (1) analyst forecast dispersion, (2) machine-based difference of opinion (DO), and (3) information asymmetry (IA) as in \cite{wang2025}. Panel B reports market liquidity and trading outcomes, including (1) stock turnover, (2) idiosyncratic volatility, and (3) bid--ask spread. $\Delta Y$ is constructed as the average value of $Y$ over the earnings-announcement month and the subsequent two months minus the average value of $Y$ over the two months preceding the earnings-announcement month. The key independent variable is $PostGPT$, which equals zero for November 2022 and earlier and equals one for December 2022 and later. Control variables include $Reversal$, $Momentum$, $LnSize$, $Turnover$, and $BM$. All specifications include firm fixed effects. Standard errors are two-way clustered by firm and date and are reported in parentheses. ***, **, and * denote statistical significance at the 1\%, 5\%, and 10\% levels, respectively.
\end{minipage}

\vspace{3mm}
\centering
\footnotesize

\begin{tabularx}{\linewidth}{p{2cm} *{3}{>{\centering\arraybackslash}X}}
\toprule
\multicolumn{4}{l}{\textbf{Panel A. Disagreement and Information Asymmetry}} \\
\midrule
& $\Delta AnalystDispersion_{i,t}$
& $\Delta DO_{i,t}$ 
& $\Delta IA_{i,t}$ \\
\cmidrule(lr){2-2}\cmidrule(lr){3-3}\cmidrule(lr){4-4}
& (1) & (2) & (3) \\
\midrule

$PostGPT_{t}$
& 2.180$^{**}$ & 10.154$^{**}$ & -1.109$^{*}$ \\
& (0.997) & (3.782) & (0.577) \\

$Reversal_{i,t-1}$
& 2.919 & 3.839 & -6.155$^{***}$ \\
& (6.483) & (11.029) & (2.062) \\

$Momentum_{i,t-1}$
& -3.143$^{***}$ & -4.496$^{**}$ & 0.693$^{**}$ \\
& (0.938) & (2.154) & (0.319) \\

$LnSize_{i,t-1}$
& 0.756 & 0.941 & -0.423 \\
& (1.457) & (2.344) & (0.551) \\

$Turnover_{i,t-1}$
& 0.012 & 0.201$^{***}$ & -0.057$^{***}$ \\
& (0.041) & (0.049) & (0.011) \\

$BM_{i,t-1}$
& -2.325 & 2.598 & 0.351 \\
& (2.213) & (2.351) & (0.469) \\

\midrule
Firm FE
& Yes & Yes & Yes \\
\# of Obs
& 13{,}398 & 13{,}398 & 13{,}398 \\
$R^{2}$
& 0.114 & 0.212 & 0.170 \\
\bottomrule
\end{tabularx}

\vspace{2mm}

\begin{tabularx}{\linewidth}{p{2cm} *{3}{>{\centering\arraybackslash}X}}
\multicolumn{4}{l}{\textbf{Panel B. Liquidity and Trading Outcomes}} \\
\midrule
& $\Delta Turnover_{i,t}$ 
& $\Delta IVOL_{i,t}$
& $\Delta Spread_{i,t}$ \\
\cmidrule(lr){2-2}\cmidrule(lr){3-3}\cmidrule(lr){4-4}
& (1) & (2) & (3) \\

\midrule

$PostGPT_{t}$
& 1.303$^{***}$ & 0.123$^{**}$ & -1.038 \\
& (0.445) & (0.057) & (3.453) \\

$Reversal_{i,t-1}$
& -2.623$^{*}$ & -0.712$^{***}$ & -15.267$^{*}$ \\
& (1.488) & (0.146) & (8.460) \\

$Momentum_{i,t-1}$
& -0.685$^{*}$ & -0.021 & -1.508 \\
& (0.358) & (0.040) & (2.944) \\

$LnSize_{i,t-1}$
& -0.463 & 0.014 & 7.137$^{**}$ \\
& (0.533) & (0.037) & (3.401) \\

$Turnover_{i,t-1}$
& -0.356$^{***}$ & -0.023$^{***}$ & -0.273$^{***}$ \\
& (0.018) & (0.002) & (0.065) \\

$BM_{i,t-1}$
& -0.789 & 0.110$^{**}$ & 9.137$^{**}$ \\
& (0.686) & (0.052) & (3.717) \\

\midrule
Firm FE
& Yes & Yes & Yes \\
\# of Obs
& 13{,}398 & 13{,}398 & 13{,}398 \\
$R^{2}$
& 0.293 & 0.243 & 0.119 \\
\bottomrule
\end{tabularx}

\end{table}
\clearpage

\appendix
\renewcommand{\thesection}{Appendix~\Alph{section}}

\setcounter{table}{0}
\setcounter{figure}{0}
\renewcommand{\thetable}{A\arabic{table}}
\renewcommand{\thefigure}{A\arabic{figure}}

\clearpage
\section*{Appendix}

\begin{figure}[!htbp]
\centering
\caption{Topic Transitions from Round 1 to Round 2}
\label{app_fig:topic_transition_r1_r2}

\begin{subfigure}[t]{0.98\textwidth}
\centering
\includegraphics[width=0.92\textwidth]{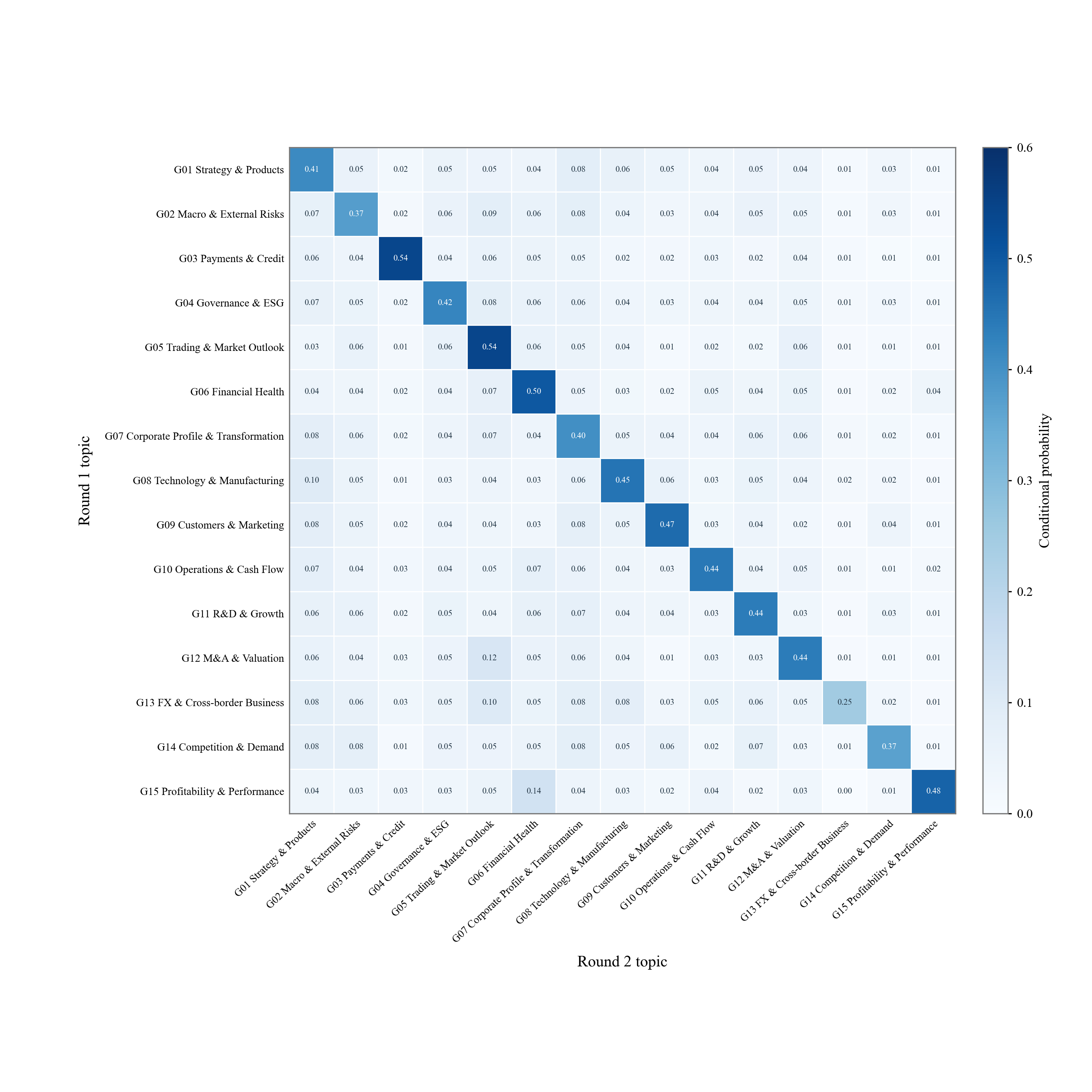}
\end{subfigure}

\begin{minipage}{0.92\textwidth}
\footnotesize
\textit{Notes:} This figure reports topic transition probabilities from Round 1 to Round 2 within the same conversation.
\end{minipage}
\end{figure}

\clearpage

\begin{figure}[!htbp]
\centering
\caption{Topic Transitions from Round 1 to the Final Round}
\label{app_fig:topic_transition_r1_last}

\begin{subfigure}[t]{0.98\textwidth}
\centering
\includegraphics[width=0.92\textwidth]{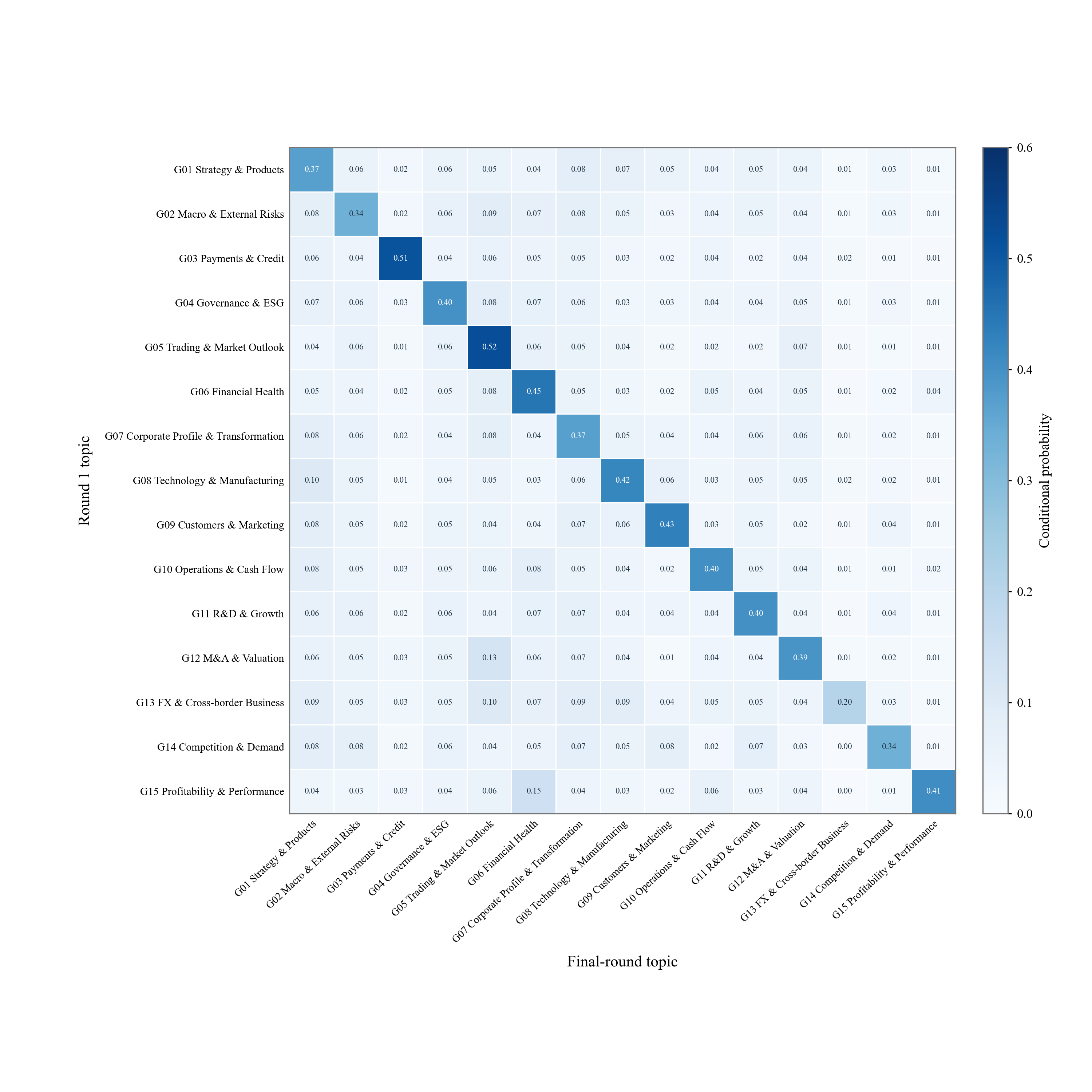}
\end{subfigure}

\begin{minipage}{0.92\textwidth}
\footnotesize
\textit{Notes:} This figure reports topic transition probabilities from Round 1 to the final round within the same conversation. 
\end{minipage}
\end{figure}

\clearpage

\begingroup
\singlespacing
\setlength{\parskip}{0pt}
\begin{center}
\footnotesize
\setlength{\tabcolsep}{4pt}
\setlength{\extrarowheight}{1pt}
\renewcommand{\arraystretch}{1.15}

\begin{longtable}{L{0.23\linewidth}L{0.54\linewidth}L{0.17\linewidth}}
\caption{Variable Definitions}
\label{tab:variable_definitions} \\
\toprule
\textbf{Variable} & \textbf{Construction} & \textbf{Description} \\
\midrule
\endfirsthead

\multicolumn{3}{c}{\tablename\ \thetable\ -- Continued} \\
\toprule
\textbf{Variable} & \textbf{Construction} & \textbf{Description} \\
\midrule
\endhead

\bottomrule
\endfoot

\multicolumn{3}{l}{\textbf{Panel A: Tone and Text Variables}} \\
\midrule

$Tone$
& $Tone=s_{\text{pos}}-s_{\text{neg}}$, where $s_{\text{pos}}$ and $s_{\text{neg}}$ are the FinBERT-implied positive and negative sentiment shares of the corresponding text \citep{huang2023finbert}. Superscripts indicate the text source, with $Human$ for user prompts and $GAI$ for GAI answers.
& Text tone. \\

$|Tone^{Human}|$
& Absolute value of $Tone^{Human}$.
& Belief polarization. \\

$Length$
& Number of words in the corresponding text, computed separately for user prompts and GAI answers. Superscripts indicate the text source when needed.
& Text length. \\

$Readability$
& Share of words in the corresponding text that appear in a high-frequency dictionary, computed separately for user prompts and GAI answers. Superscripts indicate the text source when needed.
& Text readability. \\

\midrule
\multicolumn{3}{l}{\textbf{Panel B: Disagreement and Dispersion Measures}} \\
\midrule

$Dispersion$
& Population standard deviation of user-prompt tone across all prompts in the same firm--date--round cell.
& Total disagreement. \\

$Dispersion^{Within}$
& Square root of the topic-share-weighted average within-topic population variance of user-prompt tone.
& Within-topic disagreement. \\

$Dispersion^{Between}$
& Square root of the topic-share-weighted variance of topic-level mean user-prompt tone around the firm--date--round mean.
& Between-topic disagreement. \\

$LengthSD$
& Population standard deviation of text length within a firm--date--round cell. Superscripts indicate the text source, with $Human$ for user prompts and $GAI$ for GAI answers.
& Dispersion of text length. \\

$ReadabilitySD$
& Population standard deviation of text readability within a firm--date--round cell. Superscripts indicate the text source, with $Human$ for user prompts and $GAI$ for GAI answers.
& Dispersion of text readability. \\

\midrule
\multicolumn{3}{l}{\textbf{Panel C: Topic Persistence and GAI Answer Characteristics}} \\
\midrule

$TopicPersistence$
& Indicator equal to one if the topic in Round~2 is the same as the topic in Round~1 within the same conversation.
& Continuation of the Round~1 topic. \\

$Source^{GAI}$
& Indicator equal to one if the Round~1 GAI answer provides explicit information sources.
& Source provision. \\

$SourceCount^{GAI}$
& Number of information sources provided in the Round~1 GAI answer.
& Number of provided sources. \\

$HardInfo$
& Indicator equal to one if the Round~1 topic is classified as hard-information intensive.
& Hard-information topic. \\

\midrule
\multicolumn{3}{l}{\textbf{Panel D: Return Variables and Stock Characteristics}} \\
\midrule

$Ret$
& Stock return over the corresponding future horizon after the conversation date.
& Future stock return. \\

$Reversal$
& Cumulative stock return over the prior 21 trading days, using adjusted closing prices.
& Short-term reversal. \\

$Momentum$
& Cumulative return from trading day $t-252$ to trading day $t-21$, using adjusted closing prices.
& Momentum. \\

$LnSize$
& Natural logarithm of market capitalization.
& Firm size. \\

$Turnover$
& Average daily turnover over the prior 21 trading days, where daily turnover equals traded shares divided by float shares.
& Past-month turnover. \\

$BM$
& Book equity from the 2024 semiannual consolidated financial statement divided by market capitalization.
& Book-to-market ratio. \\

$News$
& $(\sum Posnews_{All}-\sum Negnews_{All})/(\sum Posnews_{All}+\sum Negnews_{All})$. CFND news is matched to firm--dates by market closing time. The variable is set to zero when there is no news.
& News tone. \\

\midrule
\multicolumn{3}{l}{\textbf{Panel E: Market-Level Event-Window Variables}} \\
\midrule

$PostGPT$
& Indicator equal to one for December 2022 and later, and zero otherwise.
& Post-ChatGPT period. \\

$\Delta Spread$
& Relative bid-ask spread constructed from daily trading data.
& Market liquidity. \\

$\Delta IA$
& Information-asymmetry component of market friction disagreement (MFD), estimated using the machine-learning decomposition method in Liu et al.~(2025).
& Information asymmetry. \\

$\Delta AnalystDispersion$
& Dispersion of analysts' earnings forecasts across analysts following the same firm.
& Analyst forecast dispersion. \\

$\Delta Turnover$
& Stock turnover ratio, measured as trading volume divided by shares outstanding.
& Trading activity. \\

$\Delta IVOL$
& Idiosyncratic volatility estimated from residual stock returns.
& Idiosyncratic volatility. \\

$\Delta DO$
& Difference-of-opinion component of market friction disagreement (MFD), estimated using the machine-learning decomposition method in Liu et al.~(2025).
& Difference of opinion. \\

\end{longtable}
\end{center}
\endgroup

\clearpage
\begingroup
\singlespacing
\footnotesize
\setlength{\tabcolsep}{3pt}
\setlength{\LTpre}{2pt}
\setlength{\LTpost}{2pt}
\setlength{\LTcapwidth}{\textwidth}
\renewcommand{\arraystretch}{1.15}

\begin{longtable}{@{}>{\raggedright\arraybackslash}p{2.85cm}>{\raggedright\arraybackslash}p{6.05cm}>{\raggedright\arraybackslash}p{6.55cm}@{}}
\caption{Topic Definitions and Keyword Examples}
\label{app:topic_classification} \\
\toprule
\textbf{Topic Name} & \textbf{Description} & \textbf{Keyword Examples} \\
\midrule
\endfirsthead

\multicolumn{3}{c}{\tablename\ \thetable\ -- Continued} \\
\toprule
\textbf{Topic Name} & \textbf{Description} & \textbf{Keyword Examples} \\
\midrule
\endhead

\midrule
\multicolumn{3}{r}{\textit{Continued on next page}} \\
\endfoot

\bottomrule
\endlastfoot

Strategy \& Products
& Corporate strategy, organizational management, product portfolios, partnerships, and firms' positioning and resource allocation.
& strategy; product; management; partnership; operations; organization; product line; supplier; market share; brand value \\

Macro \& External Risks
& Macroeconomic conditions, government policies, industry trends, trade, energy, logistics, and other external risks affecting firms.
& policy; industry; risk; economy; government; energy; logistics; exports; trade; tariffs \\

Payments \& Credit
& Banking, lending, payment services, financing, deposits, credit, and other financial-institution activities.
& bank; loan; payment; financing; interest rate; deposit; credit; commercial bank; financial institution; liquidity \\

Governance \& ESG
& Corporate governance, auditing, regulatory oversight, disclosure, ESG, legal compliance, fraud, and enforcement-related issues.
& governance; audit; regulation; disclosure; ESG; law; internal control; investigation; fraud; penalty \\

Trading \& Market Outlook
& Stock trading, market movements, price forecasts, trading signals, investor sentiment, and short-run market expectations.
& stock; stock price; trading; market; index; market conditions; forecast; price trend; sentiment; fundamentals \\

Financial Health
& Firms' financial condition, operating efficiency, solvency, asset quality, and accounting indicators used to assess financial soundness.
& profitability; solvency; financial indicators; leverage ratio; current ratio; turnover ratio; accounts receivable; inventory; liabilities; financial condition \\

Corporate Profile \& Transformation
& Firm characteristics, corporate development, digital transformation, industrial upgrading, overseas expansion, and changes in business organization.
& transformation; digitalization; industry; supply chain; strategy; upgrading; overseas; competitors; green transition; productivity \\

Technology \& Manufacturing
& Technology development, artificial intelligence, semiconductors, advanced manufacturing, automobiles, batteries, and related innovation activities.
& technology; AI; chips; computing power; R\&D; manufacturing; automobiles; batteries; equipment; 5G \\

Customers \& Marketing
& Customers, brands, marketing strategy, consumer demand, sales channels, retailing, and product promotion.
& customer; brand; marketing; consumer; channel; sales; service; demand; retail; e-commerce \\

Operations \& Cash Flow
& Production, procurement, operating activities, project execution, contracting, and firms' cash-flow generation and financing activities.
& production; operations; procurement; cash flow; project; contract; order; raw materials; financing; tender \\

R\&D \& Growth
& Research and development, technological capability, firm growth, sales expansion, market-share changes, and operating development.
& R\&D; growth; research; technology; market share; sales volume; growth rate; scale; manufacturing; product \\

M\&A \& Valuation
& Mergers and acquisitions, restructuring, ownership changes, equity financing, shareholder actions, and corporate valuation.
& merger and acquisition; restructuring; acquisition; valuation; equity; shareholder; shareholding; share repurchase; P/E ratio; P/B ratio \\

Foreign Exchange (FX) \& Cross-border Business
& Foreign-exchange exposure and cross-border business activities involving foreign currencies, overseas subsidiaries, and international operations.
& exchange rate; renminbi; U.S. dollar; euro; foreign exchange; subsidiary; Thailand; wholly owned; equity investment; photovoltaics \\

Competition \& Demand
& Market competition, customer demand, competitive pressure, cost conditions, industry environment, and changes in firms' operating environment.
& market; competition; demand; competitiveness; environment; challenge; pressure; cost; industry; growth \\

Profitability \& Performance
& Firm operating performance and profitability, including revenue, earnings, margins, costs, expenses, and year-on-year growth.
& revenue; net income; profit; operating revenue; growth; growth rate; year-on-year; gross margin; profit margin; cost \\

\end{longtable}

\endgroup

\clearpage

\begin{table}[!htbp]
\centering
\caption{Dispersion Using Fixed Round-1 Topic Weights}
\label{tab:fixed_round1_topic_weights}
\footnotesize
\setlength{\tabcolsep}{2.5pt}
\renewcommand{\arraystretch}{0.88}
\begin{minipage}{\linewidth}
\footnotesize
\setstretch{1.10}
This table reports panel regression results on how user disagreement evolves with GAI use across conversation rounds. Columns (1), (3), and (5) compare Round~2 with Round~1 using $D^{Round2}$, while Columns (2), (4), and (6) compare the final round with Round~1 using $D^{Final}$. The dependent variables are total, within-topic, and between-topic dispersion, respectively. For each comparison, we retain topics observed in both rounds and apply their Round~1 shares as fixed weights in both rounds. Controls include prompt length, prompt readability, firm characteristics $Reversal$, $Momentum$, $LnSize$, $Turnover$, $BM$, and $News$. All specifications include firm and date fixed effects. Standard errors are two-way clustered by firm and date and are reported in parentheses. ***, **, and * denote significance at the 1\%, 5\%, and 10\% levels, respectively.
\end{minipage}
\par\vspace{0.75em}
\begin{tabularx}{\linewidth}{XYYYYYY}
\toprule
& \multicolumn{2}{c}{$Dispersion_{i,t,r}$}
& \multicolumn{2}{c}{$Dispersion^{Within}_{i,t,r}$}
& \multicolumn{2}{c}{$Dispersion^{Between}_{i,t,r}$} \\
\cmidrule(lr){2-3}\cmidrule(lr){4-5}\cmidrule(lr){6-7}
& (1) & (2) & (3) & (4) & (5) & (6) \\
\midrule
$D^{Round2}_{i,t,r}$
& 0.371$^{**}$ &
& -0.367$^{***}$ &
& 0.697$^{***}$ & \\
& (0.173) &
& (0.113) &
& (0.137) & \\
$D^{Final}_{i,t,r}$
& & 0.660$^{***}$
& & -0.333$^{**}$
& & 0.954$^{***}$ \\
& & (0.210)
& & (0.139)
& & (0.157) \\
$LengthSD^{Human}_{i,t,r}$
& 101.795$^{***}$ & 98.779$^{***}$ & 30.695$^{***}$ & 30.317$^{***}$ & 80.907$^{***}$ & 78.049$^{***}$ \\
& (8.264) & (7.475) & (4.538) & (3.995) & (6.646) & (6.245) \\
$ReadabilitySD^{Human}_{i,t,r}$
& 36.191$^{***}$ & 38.459$^{***}$ & 18.290$^{***}$ & 19.706$^{***}$ & 23.251$^{***}$ & 24.221$^{***}$ \\
& (2.241) & (2.474) & (1.629) & (1.743) & (1.586) & (1.681) \\
$Reversal_{i,t}$
& 3.608$^{**}$ & 4.222$^{***}$ & 3.559$^{***}$ & 3.783$^{***}$ & 1.161 & 1.584 \\
& (1.709) & (1.574) & (1.182) & (1.175) & (1.261) & (1.183) \\
$Momentum_{i,t}$
& 2.842 & 3.596$^{**}$ & 1.991$^{*}$ & 1.658$^{*}$ & 1.073 & 2.300$^{*}$ \\
& (1.859) & (1.626) & (1.041) & (0.953) & (1.571) & (1.349) \\
$LnSize_{i,t}$
& -0.923 & -1.910 & 0.757 & -0.338 & -1.732 & -1.886 \\
& (2.455) & (2.435) & (1.607) & (1.758) & (2.254) & (2.088) \\
$Turnover_{i,t}$
& 5.559 & 5.048 & 4.639 & 6.616 & 1.342 & 0.120 \\
& (12.484) & (11.008) & (8.390) & (8.528) & (9.771) & (7.913) \\
$BM_{i,t}$
& 0.542 & 1.513$^{***}$ & 1.279$^{**}$ & 1.925$^{***}$ & -0.306 & 0.212 \\
& (0.871) & (0.522) & (0.627) & (0.467) & (0.706) & (0.535) \\
$News_{i,t}$
& 0.151 & 0.142 & 0.178 & 0.217 & 0.002 & -0.037 \\
& (0.245) & (0.300) & (0.182) & (0.209) & (0.244) & (0.258) \\
\midrule
Firm FE & Yes & Yes & Yes & Yes & Yes & Yes \\
Date FE & Yes & Yes & Yes & Yes & Yes & Yes \\
\# of Obs & 12{,}806 & 12{,}492 & 12{,}806 & 12{,}492 & 12{,}806 & 12{,}492 \\
$R^{2}$ & 0.228 & 0.231 & 0.186 & 0.189 & 0.197 & 0.201 \\
\bottomrule
\end{tabularx}
\end{table}
\clearpage

\begin{table}[!htbp]
\centering
\caption{Human User Tone Dispersion Using Another Sample}
\label{tab:appendix_dispersion_sample}
\footnotesize
\setlength{\tabcolsep}{3pt}
\renewcommand{\arraystretch}{0.88}
\begin{minipage}{\linewidth}
\footnotesize
\setstretch{1.10}
This table repeats the conversation--round analysis in Panel B of Table~\ref{tab:GAIandUserDisagreement} using the same underlying prompt sample as the dispersion analysis in Panel A, which requires at least two distinct users within each firm--date. The dependent variable is $|Tone^{Human}|$, measured at the conversation--round level. Columns (1)--(2) compare Round~2 with Round~1 using $D^{Round2}$, while Columns (3)--(4) compare the final round with Round~1 using $D^{Final}$. Controls include prompt length, prompt readability, firm characteristics $Reversal$, $Momentum$, $LnSize$, $Turnover$, $BM$, and $News$. Fixed effects are indicated at the bottom of the table. Standard errors are two-way clustered by firm and date and are reported in parentheses. ***, **, and * denote significance at the 1\%, 5\%, and 10\% levels.
\end{minipage}
\par\vspace{0.75em}
\begin{adjustbox}{max width=\linewidth}
\begin{tabularx}{\linewidth}{p{4cm} *{4}{>{\centering\arraybackslash}X}}
\toprule
& \multicolumn{4}{c}{$|Tone^{Human}_{i,t,c,r}|$} \\
\cmidrule(lr){2-5}
& (1) & (2) & (3) & (4) \\
\midrule
$D^{Round2}_{i,t,c,r}$ & 1.675$^{***}$ & 1.361$^{***}$ & & \\
& (0.208) & (0.264) & & \\
$D^{Final}_{i,t,c,r}$ & & & 2.142$^{***}$ & 1.693$^{***}$ \\
& & & (0.223) & (0.285) \\
$Length^{Human}_{i,t,c,r}$ & & 86.891$^{***}$ & & 83.260$^{***}$ \\
& & (8.867) & & (9.386) \\
$Readability^{Human}_{i,t,c,r}$ & & 7.097$^{***}$ & & 7.698$^{***}$ \\
& & (1.446) & & (1.403) \\
$Reversal_{i,t}$ & & 2.739 & & 4.213 \\
& & (4.202) & & (4.110) \\
$Momentum_{i,t}$ & & 7.422 & & 8.676$^{*}$ \\
& & (4.892) & & (4.551) \\
$LnSize_{i,t}$ & & 3.141 & & 0.114 \\
& & (7.361) & & (8.349) \\
$Turnover_{i,t}$ & & -48.917 & & -28.753 \\
& & (29.964) & & (29.787) \\
$BM_{i,t}$ & & 2.306 & & 6.850 \\
& & (6.220) & & (4.460) \\
$News_{i,t}$ & & 0.988 & & 0.854 \\
& & (0.833) & & (0.903) \\
\midrule
Firm FE & No & Yes & No & Yes \\
Date FE & No & Yes & No & Yes \\
User FE & No & Yes & No & Yes \\
Topic FE & No & Yes & No & Yes \\
\# of Obs & 58,124 & 58,124 & 58,124 & 58,124 \\
$R^{2}$ & 0.001 & 0.615 & 0.002 & 0.599 \\
\bottomrule
\end{tabularx}
\end{adjustbox}
\end{table}

\clearpage
\begin{table}[!htbp]
\centering
\caption{Dispersion and Abnormal Turnover}
\label{tab:dispersion_trading_outcomes}
\footnotesize
\setlength{\tabcolsep}{3pt}
\renewcommand{\arraystretch}{1.05}
\begin{minipage}{\linewidth}
\footnotesize
\setstretch{1.05}
This table reports firm--date-level panel regression results on the relation between user-tone dispersion and future abnormal turnover across conversation rounds. Panels A, B, and C use user-tone dispersion measured in Round~1, Round~2, and the final round, respectively. Within each panel, the dependent variables are abnormal turnover over $[t,t+1]$, $[t,t+2]$, $[t,t+3]$, and $[t,t+5]$, abbreviated as $AbTurn$. Abnormal turnover is calculated as turnover over the corresponding future window minus average turnover over $[t-60,t-1]$. Control variables include $Reversal$, $Momentum$, $LnSize$, $Turnover$, $BM$, and $News$. The common controls and fixed effects reported after Panel C apply to all panels and columns. Standard errors are two-way clustered by firm and date and are reported in parentheses. ***, **, and * denote statistical significance at the 1\%, 5\%, and 10\% levels, respectively.
\end{minipage}
\par\vspace{0.75em}

\begin{tabularx}{\linewidth}{p{4cm} *{4}{>{\centering\arraybackslash}X}}
\toprule
& $AbTurn_{i,[t,t+1]}$ & $AbTurn_{i,[t,t+2]}$ & $AbTurn_{i,[t,t+3]}$ & $AbTurn_{i,[t,t+5]}$ \\
\cmidrule(lr){2-2}\cmidrule(lr){3-3}\cmidrule(lr){4-4}\cmidrule(lr){5-5}
& (1) & (2) & (3) & (4) \\
\midrule
\multicolumn{5}{l}{\textbf{Panel A. Dispersion Measured in Round 1}} \\
\addlinespace[0.2em]
$Dispersion^{Human}_{i,t,r=1}$ & 0.149 & 0.024 & 0.033 & 0.020 \\
& (0.240) & (0.235) & (0.215) & (0.200) \\
\# of Obs & 7{,}438 & 7{,}438 & 7{,}438 & 7{,}438 \\
$R^{2}$ & 0.653 & 0.673 & 0.680 & 0.684 \\
\addlinespace[0.4em]
\midrule
\multicolumn{5}{l}{\textbf{Panel B. Dispersion Measured in Round 2}} \\
\addlinespace[0.2em]
$Dispersion^{Human}_{i,t,r=2}$ & 0.563$^{**}$ & 0.358$^{*}$ & 0.376$^{*}$ & 0.358$^{*}$ \\
& (0.236) & (0.214) & (0.214) & (0.204) \\
\# of Obs & 7{,}438 & 7{,}438 & 7{,}438 & 7{,}438 \\
$R^{2}$ & 0.654 & 0.673 & 0.680 & 0.684 \\
\addlinespace[0.4em]
\midrule
\multicolumn{5}{l}{\textbf{Panel C. Dispersion Measured in the Final Round}} \\
\addlinespace[0.2em]
$Dispersion^{Human}_{i,t,r=-1}$ & 0.481$^{**}$ & 0.445$^{**}$ & 0.460$^{**}$ & 0.416$^{*}$ \\
& (0.229) & (0.220) & (0.224) & (0.212) \\
\# of Obs & 7{,}438 & 7{,}438 & 7{,}438 & 7{,}438 \\
$R^{2}$ & 0.653 & 0.673 & 0.680 & 0.684 \\
\midrule
Controls & Yes & Yes & Yes & Yes \\
Firm FE & Yes & Yes & Yes & Yes \\
Date FE & Yes & Yes & Yes & Yes \\
\bottomrule
\end{tabularx}
\end{table}

\end{document}